\documentclass[aps,pra,twocolumn,superscriptaddress,longbibliography,10pt,floatfix]{revtex4-2}

\usepackage[T1]{fontenc}
\usepackage{lmodern}
\usepackage{amsmath,amssymb,amsthm,mathtools,bm}
\usepackage{graphicx,booktabs,array,xcolor,hyperref}
\usepackage{tikz}
\usepackage{needspace}
\usepackage[british]{babel}
\addto\captionsbritish{}
\usepackage{microtype}
\graphicspath{{figures/}}
\hypersetup{colorlinks=true,linkcolor=blue!50!black,citecolor=blue!50!black,urlcolor=blue!50!black}
\newtheorem{theorem}{Theorem}
\newtheorem{lemma}{Lemma}
\newtheorem{proposition}{Proposition}
\newtheorem{corollary}{Corollary}
\theoremstyle{definition}
\newtheorem{definition}{Definition}
\newcommand{\Tr}{\operatorname{Tr}}
\newcommand{\rank}{\operatorname{rank}}
\newcommand{\SR}{\operatorname{SR}}

\newcommand{\F}{\mathcal F}

\newcommand{\Lc}{\mathcal L}

\newcommand{\id}{\mathbb{I}}

\newcommand{\FF}{\mathbb F}
\newcommand{\ket}[1]{|#1\rangle}
\newcommand{\bra}[1]{\langle#1|}
\newcommand{\braket}[2]{\langle#1|#2\rangle}
\newcommand{\proj}[1]{|#1\rangle\!\langle#1|}
\begin{document}
\title{Exact Activation Boundaries and Robust Certification of Genuine Multipartite Steering}
\author{Pritam Roy}
\email{roy.pritamphy@gmail.com}
\affiliation{S. N. Bose National Centre for Basic Sciences, Block JD, Sector III, Salt Lake, Kolkata 700106, India}
\begin{abstract}
Genuine multipartite entanglement (GME) cannot always be certified when some measurement devices are uncharacterised. We determine three exact boundaries for its certification through genuine multipartite steering (GMS). With one untrusted laboratory, a pure GME state reveals every incompatible finite measurement family on its occupied Schmidt support precisely when the trusted support contains no two-dimensional subspace with a fixed factor across a trusted bipartition. For $k$ untrusted laboratories with orthogonal unbiased binary measurement pairs of equal sharpness within each qubit block, a shared state capable of generating GMS exists if and only if $\prod_{j=1}^k\eta_j^{\max}>1/\sqrt{2}$, where $\eta_j^{\max}$ is the largest local block sharpness. The converse follows from a decomposition of the joint measurement effects that yields a biseparable realisation of the complete assemblage for every input state. Stabiliser inequalities that do not require ideal trusted marginals attain the device boundary on structured graph states and, with probability tending to one, on $G(n,1/2)$ graph states for every size-$k$ untrusted subset when $k=o(n)$. For a globally depolarised five-cycle with unsharp orthogonal $X,Y$ measurements at two adjacent untrusted vertices, we establish the exact assemblage condition $v(4\eta_A\eta_B-2\sqrt{2}+2)>2$, where $v$ is the visibility. The resulting interval of genuine entanglement without GMS quantifies the certification loss for this measurement configuration.
\end{abstract}
\maketitle

\section{Introduction}\label{sec:intro}

In a multipartite experiment, entanglement may involve all laboratories even when the available measurement data cannot establish that it does. The problem is particularly acute when several laboratories use imperfect and uncharacterised devices. Genuine multipartite entanglement (GME) excludes convex mixtures of states separable across different bipartitions~\cite{Horodecki2009,GuhneToth2009}. To certify GME under partial device trust, the observed conditional states and outcome probabilities must rule out every such mixture, allowing arbitrary quantum measurements at the untrusted sites. A failed witness test does not establish that certification is impossible: a different witness or a different shared state may succeed. A biseparable model for the complete assemblage, by contrast, excludes every assemblage-based certificate for that experiment.

Quantum steering, introduced by Schr\"odinger~\cite{Schrodinger1935} in response to the Einstein--Podolsky--Rosen paradox~\cite{EPR1935}, occupies an intermediate position between entanglement and Bell nonlocality~\cite{Brunner2014,Wiseman2007,Quintino2015}. Its asymmetric trust structure~\cite{UolaReview2020,CavalcantiReview2017} underlies protocols for one-sided device-independent self-testing~\cite{SupicHoban2016,Goswami2018,Sarkar2023SelfTesting}, key distribution~\cite{Branciard2012,Tomamichel2013,MasiniSarkar2026,Roy2026QKD,Mothsara2026,GhoshRajSarkar2026}, randomness certification~\cite{Passaro2015}, secret sharing~\cite{Kogias2017,Xiang2017} and teleportation~\cite{He2015Teleportation}, as well as tasks involving subchannel discrimination and the remote generation of Wigner negativity~\cite{PianiWatrous2015,Walschaers2020}. Here we focus on the more basic question of when the state and local measurements permit certification of GME.

For two parties, measurement incompatibility~\cite{Heinosaari2016,GuhneReview2023} is necessary and sufficient for steering with a suitable shared state~\cite{Uola2014,Quintino2014,Uola2015}. This correspondence admits quantitative and computational characterisations~\cite{CavalcantiQuant2016,Designolle2019,PortoLP2026}. Exact qubit joint-measurability criteria~\cite{Busch1986,Yu2010} also underlie uncertainty-based steering tests~\cite{Walborn2011,Schneeloch2013,Pramanik2014,Krivachy2018}. The corresponding relation to Bell nonlocality is more restrictive: incompatible binary pairs admit Bell-violating realisations~\cite{Wolf2009}, but there are incompatible families admitting local models~\cite{Quintino2016,Hirsch2018,Bene2018}. Additional parties can enable activation~\cite{Plavala2025}, whereas fixing both local measurement families can obstruct Bell violation even when each family is incompatible~\cite{Ghosh2025}.

Genuine multipartite steering (GMS)~\cite{HeReid2013,Cavalcanti2015GMS} is the criterion for GME certification adopted here. Excluding steering models across a single bipartition does not suffice, since different biseparable terms can be entangled across different cuts. GME need not entail Bell nonlocality~\cite{Bowles2016} or steering across a given bipartition~\cite{Augusiak2018}. Entropic and fine-grained tests~\cite{Riccardi2018,Costa2018,Gupta2022AVN}, different trust allocations~\cite{Jebaratnam2016,Jebaratnam2018}, optical experiments~\cite{Armstrong2015,Mattar2017}, sequential measurements~\cite{Gupta2021Sequential} and distillation~\cite{Gupta2021} address different aspects of multipartite steering. A classification of the states and distributed measurement devices that can certify GME requires accounting for every biseparable cut and its mixtures.

Porto \emph{et al.}~\cite{Porto2026} established that, with one untrusted party, incompatible measurement families generate GMS on pure states with permutation-symmetric trusted Schmidt vectors and a full-rank untrusted marginal. For three qubits, their result and the GHZ/W classification~\cite{DurVidalCirac2000} imply universal activation by pure GME states, as explained in Sec.~\ref{sec:pure}. Porto \emph{et al.} also exhibited an obstruction using incompatible equally unsharp orthogonal Pauli pairs and, in their Theorem~3, gave a necessary-and-sufficient measurement-decomposition criterion for two untrusted parties: the joint effects admit a sum of positive operator-valued terms with a classical response at one site, or a quantum correlation between the two sites, precisely when no shared state can generate GMS. The criterion is general but does not by itself give a scalar boundary for a distributed collection of noisy devices.

Our collective activation theorem solves this problem in closed form for any number of untrusted laboratories whose two measurements have the orthogonal qubit-block structure of Eq.~\eqref{eq:block-pauli}. Local sharpnesses may differ between laboratories and blocks. An exact convex decomposition of the product effects [Eq.~\eqref{eq:noise-concentration}] concentrates independent outcome noise at one site in each component. For two untrusted parties below the boundary, this supplies a constructive instance of the decomposition of Porto \emph{et al.}, using only terms with a classical response at one of the two sites. The construction extends to arbitrary numbers of untrusted laboratories. Above the boundary, a GHZ realisation attains the required violation. Consequently, even if every pair of devices can certify GME with a suitable state, the entire collection need not be able to do so.

The state-dependent question is different. With a fixed pure GME state and one untrusted laboratory, we identify the exact geometric obstruction to activation of every incompatible measurement family on the occupied Schmidt support. The criterion replaces permutation symmetry with a condition on fixed-factor subspaces of the trusted support. It applies at arbitrary finite local dimensions and, in particular, to every pure GME state of Schmidt rank two across the untrusted-versus-trusted cut.

Graph states~\cite{Raussendorf2001,HeinReview2006,BellGraphSecret2014,RoyGupta2026Cloning} allow the collective limit to be tested beyond GHZ resources. Their entanglement and local Clifford structure~\cite{Hein2004,VanDenNest2004} are well suited to stabiliser methods developed for entanglement detection~\cite{TothGuhne2005,TothGuhnePRA,Jungnitsch2011,Szczepaniak2025}, self-testing~\cite{Baccari2020} and steering~\cite{Li2015,Sarkar2026}. We derive inequalities that remain valid when the trusted stabiliser expectations are not ideal. These inequalities attain the device boundary for sparse triangular-tree resources and, under the stated asymptotic regime, for Erd\H{o}s--R\'enyi random graphs~\cite{ErdosRenyi1959,Gilbert1959}. For a fixed noisy five-cycle, the same approach gives a witness and a matching biseparable model. Comparison with the known GME threshold~\cite{GuhneJungnitsch2011GraphDiagonal} then identifies which entangled states in this family cannot be certified with the specified devices.

Section~\ref{sec:framework} defines the assemblage and the measurement class. Section~\ref{sec:activation} separates the three optimisation domains and establishes the support and collective activation theorems. Sections~\ref{sec:graphs} and~\ref{sec:generic} identify graph states attaining the collective limit. Section~\ref{sec:robust} treats source noise, calibration and finite statistics, including the exact five-cycle assemblage boundary. Section~\ref{sec:discussion} discusses the scope and open questions.

\section{Preliminaries}\label{sec:framework}

\subsection{Genuine multipartite steering}

Consider an $n$-partite quantum system partitioned into a set
$U$ of untrusted parties and a set $R$ of individually trusted
parties. For two untrusted parties $A$ and $B$, let $A_{a|x}$
and $B_{b|y}$ denote the POVM effects corresponding to
measurement settings $x,y$ and outcomes $a,b$, respectively.
For arbitrary $U$ of size $k$, let $\boldsymbol a$ and $\boldsymbol x$ denote the outcome and setting strings. The assemblage is
\begin{equation}\label{eq:general-assemblage}
\sigma^R_{\boldsymbol a|\boldsymbol x}=\Tr_U\left[\left(\bigotimes_{j\in U}M^{(j)}_{a_j|x_j}\otimes I_R\right)\rho_{UR}\right].
\end{equation}
For two untrusted laboratories this reduces to
\begin{equation}\label{eq:assemblage}
\sigma^R_{ab|xy}=
\Tr_{AB}[(A_{a|x}\otimes B_{b|y}\otimes\id_R)\rho_{ABR}].
\end{equation}
The assemblage elements are positive semidefinite and satisfy
the no-signalling conditions: $\sum_a\sigma^R_{ab|xy}$ is
independent of $x$, and $\sum_b\sigma^R_{ab|xy}$ is independent
of $y$. The trusted marginal $\rho_R=\sum_{a,b}\sigma^R_{ab|xy}$
is therefore independent of both settings, with
$\Tr(\rho_R)=1$.

An $n$-partite quantum state is biseparable if it admits a
convex decomposition into states separable across possibly
different bipartitions~\cite{GuhneToth2009},
\begin{equation}\label{eq:biseparable-def}
\rho_{\mathrm{BS}}=
\sum_{S|\bar S}p_{S|\bar S}\rho^{\mathrm{sep}}_{S|\bar S},
\end{equation}
where $S|\bar S$ denotes a nontrivial bipartition of the
$n$ parties, $\rho^{\mathrm{sep}}_{S|\bar S}$ is a normalised
state separable across that bipartition, and
$p_{S|\bar S}\geq0$ with
$\sum_{S|\bar S}p_{S|\bar S}=1$. A state that does not admit
such a decomposition is GME.

\begin{definition}[Genuine multipartite steering]\label{def:gms}
For a fixed allocation of trusted and untrusted parties,
an assemblage demonstrates GMS if it cannot be reproduced
by local measurements on any biseparable state, allowing
arbitrary measurements and local Hilbert-space dimensions
at the untrusted parties while retaining the characterised
quantum description of each trusted
party~\cite{Cavalcanti2015GMS,Porto2026}.
An assemblage admitting a biseparable realisation is
referred to as non-GMS.
\end{definition}

This definition concerns certification of GME by a fixed assemblage under the specified trust allocation. It does not identify GMS with every operational notion of multipartite steering, for example those based on consistency under wirings of untrusted devices~\cite{Taddei2021Exposure}.

Experimentally, $\sigma^R_{\boldsymbol a|\boldsymbol x}$ contains both
the probability of the reported untrusted outcomes and the corresponding
conditional quantum state on the individually characterised trusted
systems. It can be probed by local trusted measurements; the full
conditional operators specify the information available from tomographically
complete trusted measurements. Restrictions on the state or measurements used to generate an
assemblage specify its intended realisation only. In particular, a
Schmidt-rank condition on the intended pure state does not constrain
the local Hilbert-space dimensions or measurements of the untrusted
parties in competing biseparable realisations.

GME is necessary for GMS but is not sufficient in general
for fixed measurements. In particular, steering across
the bipartition $U|R$ does not necessarily imply GMS among
all $n$ parties.

For a single untrusted party $A$, a non-GMS assemblage admits
the decomposition~\cite{Porto2026}
\begin{equation}\label{eq:one-nongms}
\sigma_{a|x}^R=
\sum_\lambda d(a|x,\lambda)R_\lambda+
\sum_{S|T}\sum_\mu
\tau^S_{a|x,\mu}\otimes R^T_\mu,
\end{equation}
where $S|T$ runs over all ordered nontrivial bipartitions
of $R$, including both placements of $A$ relative to each
trusted cut. Here, $d(a|x,\lambda)$ is a conditional
probability distribution, $R_\lambda$ and $R^T_\mu$ are
positive semidefinite operators, and
$\{\tau^S_{a|x,\mu}\}_{a,x}$ are subnormalised
quantum-realizable assemblages. The statistical weights
are absorbed into these operators. The first term
represents a local-hidden-state (LHS) model across $A|R$,
whereas the second term allows steering within $AS$,
with $AS$ and $T$ separated.

For two untrusted parties $A,B$ and a single trusted party
$C$, a non-GMS assemblage admits the
decomposition~\cite{Cavalcanti2015GMS,Porto2026}
\begin{align}\label{eq:tripartite-nongms}
\sigma^C_{ab|xy}
={}&\sum_\lambda p_\lambda
d_\lambda(a|x)\tau^C_{b|y,\lambda}\nonumber\\
&+\sum_\mu q_\mu
d_\mu(b|y)\tau^C_{a|x,\mu}\nonumber\\
&+\sum_\nu r_\nu
p_Q(ab|xy,\nu)\rho^C_\nu,
\end{align}
where $p_\lambda,q_\mu,r_\nu\geq0$ and
$\sum_\lambda p_\lambda+\sum_\mu q_\mu+
\sum_\nu r_\nu=1$.
The functions $d_\lambda(a|x)$ and $d_\mu(b|y)$ are
conditional probability distributions,
$\{\tau^C_{b|y,\lambda}\}_{b,y}$ and
$\{\tau^C_{a|x,\mu}\}_{a,x}$ are normalised
quantum-realizable assemblages, $\rho^C_\nu$ are normalised
quantum states, and $p_Q(ab|xy,\nu)$ denotes a bipartite
quantum correlation.

The three terms correspond to the bipartitions $A|BC$,
$B|AC$, and $AB|C$, respectively. For example, the first term
permits $B$ to steer $C$ while $A$ supplies a classical response;
the second permits $A$ to steer $C$ while $B$ supplies a classical
response; the third permits quantum correlations between $A$ and $B$
without entanglement with $C$. A convex mixture can contain all three
mechanisms, without any genuinely tripartite entangled source.
Consequently, a bipartition-wise steering test is not by itself a test
against the full model in Eq.~\eqref{eq:tripartite-nongms}. A GMS witness
must have a common bound on all three classes and their mixtures.
Eq.~\eqref{eq:one-nongms} has the analogous interpretation for a single
untrusted laboratory, including steering within a proper subset of the
parties. Appendix~\ref{app:mermin}
uses this decomposition to bound the Mermin-type steering
functional. When several parties are individually trusted,
one must also account for bipartitions that split the
trusted subsystem. The graph-state inequalities derived
below must exclude biseparable realisations across these
cuts as well. Replacing $p_Q(ab|xy,\nu)$ by arbitrary
no-signalling correlations gives a relaxation of the
non-GMS model considered here.

\subsection{Measurement incompatibility and orthogonal qubit blocks}

A measurement family $\{A_{a|x}\}$ is jointly measurable if
there exists a parent POVM $\{G_\lambda\}$ from which all
its effects can be obtained by classical postprocessing,
\begin{equation}\label{eq:jm}
A_{a|x}=\sum_\lambda d(a|x,\lambda)G_\lambda,
\end{equation}
where $G_\lambda\succeq0$, $\sum_\lambda G_\lambda=\id$,
and $d(a|x,\lambda)$ are conditional probabilities satisfying
$\sum_a d(a|x,\lambda)=1$. The measurement family is
incompatible if no such decomposition exists.

We consider two untrusted laboratories, $A$ and $B$, each
performing a pair of unbiased binary qubit measurements
along orthogonal Bloch directions. The corresponding POVM
effects are
\begin{align}\label{eq:pauli}
A_{a|x}^{(\eta_A)}&=\frac{1}{2}(\id+a\eta_A P_x),\\
B_{b|y}^{(\eta_B)}&=\frac{1}{2}(\id+b\eta_B Q_y),\nonumber
\end{align}
where $a,b\in\{+1,-1\}$ and $x,y\in\{0,1\}$ denote the
measurement outcomes and settings, respectively.
The Pauli observables satisfy $\{P_0,P_1\}=0$ and
$\{Q_0,Q_1\}=0$. The parameters $\eta_A,\eta_B\in[0,1]$
denote the independently chosen measurement sharpnesses,
with $\eta_j=0$ corresponding to completely random outcomes
and $\eta_j=1$ to projective measurements. Each local
measurement pair is incompatible if and only if
$\eta_j>1/\sqrt{2}$~\cite{Busch1986,Yu2010,GuhneReview2023}.
To extend this geometry beyond physical qubits, consider a finite
local Hilbert space $\mathcal H_j=\bigoplus_\alpha\mathcal H_{j,\alpha}$
at an untrusted laboratory $j$. We require both binary measurements
to respect the same orthogonal block decomposition. On each
two-dimensional block their effects take the form
\begin{equation}\label{eq:block-pauli}
M^{(j)}_{a|x}\big|_{\mathcal H_{j,\alpha}}
=\frac{\id_\alpha+a\eta_{j,\alpha}P^{(j,\alpha)}_x}{2},
\end{equation}
where $0\leq\eta_{j,\alpha}\leq1$ and the two Pauli observables
anticommute. Additional one-dimensional blocks may carry arbitrary
binary probability distributions, which are jointly measurable.
Define the largest qubit-block sharpness by
\begin{equation}\label{eq:max-sharpness}
\eta_j^{\max}=\max_{\alpha:\,\dim\mathcal H_{j,\alpha}=2}
\eta_{j,\alpha},
\end{equation}
with $\eta_j^{\max}=0$ if no such block exists. Joint measurability
holds exactly when $\eta_j^{\max}\leq1/\sqrt{2}$: a parent POVM can
be constructed as a direct sum of blockwise parents, and conversely
any parent compresses to a parent on each block. Eq.~\eqref{eq:pauli}
is recovered for a single qubit block. A further special case is a
pair of anticommuting Hermitian involutions with uniform sharpness
$\eta_j$ on a finite-dimensional system. Indeed, the second involution
maps the positive eigenspace of the first unitarily onto its negative
eigenspace, giving a decomposition into invariant two-dimensional
blocks with identical sharpness. This case requires even local dimension;
the optional one-dimensional blocks allow odd dimensions as well.

These structural assumptions concern only the intended measurements
used to generate an assemblage. No dimension or measurement restriction
is imposed on the competing untrusted realisations in
Definition~\ref{def:gms}. The class excludes general binary POVM pairs. Orthogonal Pauli frames with setting-independent sharpness model projective measurements followed by symmetric outcome errors. On a qubit block, the effect with sharpness $\eta$ is obtained by reversing the outcome of the ideal measurement with probability $(1-\eta)/2$. This description is useful when different laboratories have independent readout errors. It does not encompass setting-dependent sharpnesses, nonorthogonal measurement axes or correlated outcome flips. The trusted-observable calibration model in Sec.~\ref{sec:robust} addresses a different source of imperfection.

For a fixed state and measurement frame, an activation boundary separates measurement parameters that produce GMS from those that do not. The state-optimised or universal device boundary instead separates measurement families for which some shared state can generate GMS from those for which no shared state can do so. Universal activation of incompatible measurements by a fixed pure state is a separate property, defined in Theorem~\ref{thm:puregme}.

\section{Activation of genuine multipartite steering}\label{sec:activation}

The quantifiers in an activation statement depend on whether the state or the measurements are fixed. Table~\ref{tab:exact-boundaries} distinguishes universal activation of incompatible measurements by a given pure state, existence of an activating state for fixed devices, and certification of a specified noisy assemblage. The collective boundary answers the second question; it does not guarantee that every fixed state and frame attain it. The support theorem answers the first question for a single untrusted laboratory. The third question is treated for the five-cycle in Sec.~\ref{sec:robust}.

\begin{table*}[!t]
\caption{\footnotesize Three exact classification problems, distinguished by what is held fixed and what is varied. In the first row the equivalence between GMS and incompatibility on the occupied support is required for every finite POVM family; in the second the existence of one activating state suffices. The last row concerns the complete assemblage of the specified noisy experiment.}
\label{tab:exact-boundaries}
\centering
\resizebox{\linewidth}{!}{%
\begin{tabular}{llll}
\toprule
Domain & Fixed quantities and assumptions & Exact condition & Result \\
\midrule
\shortstack[l]{Universal activation\\on a fixed pure state} & \shortstack[l]{Pure GME; one untrusted party;\\finite local dimensions and POVMs} & \shortstack[l]{Universal equivalence holds\\iff Eq.~\eqref{eq:support-criterion} holds} & Thm.~\ref{thm:puregme} \\
\addlinespace
\shortstack[l]{Existence of an\\activating state} & \shortstack[l]{$k$ untrusted devices, Eq.~\eqref{eq:block-pauli};\\trusted dimensions at least two} & $\prod_j\eta_j^{\max}>1/\sqrt2$ & Thm.~\ref{thm:product} \\
\addlinespace
\shortstack[l]{Fixed noisy\\assemblage} & \shortstack[l]{Globally depolarised five-cycle;\\unsharp $X,Y$ at adjacent untrusted vertices} & $v(4\eta_A\eta_B-2\sqrt2+2)>2$ & Prop.~\ref{thm:visibility} \\
\bottomrule
\end{tabular}}
\end{table*}

\subsection{A single untrusted party: Schmidt-support criterion}\label{sec:pure}

For a pure shared state, the conditional states generated at the
trusted laboratories are confined to the trusted Schmidt support.
Incompatibility on the occupied local support suffices for steering
across $A|R$, but this does not exclude biseparable explanations
involving cuts through $R$. Whether such explanations are possible
is determined by the tensor-product structure of the support, as
the following theorem shows.

\begin{theorem}[Pure-state activation criterion]
\label{thm:puregme}
Let $\ket{\psi}_{AR}$ be a finite-dimensional pure $n$-partite GME
state, $n\geq3$, with $A$ untrusted and all parties in $R$ individually
trusted. Write $\mathcal V_A=\operatorname{supp}\rho_A$ and
$\mathcal V_R=\operatorname{supp}\rho_R$. For a finite POVM family
$\{A_{a|x}\}$, let
\begin{equation*}
\widetilde A_{a|x}=\left.\Pi_A A_{a|x}\Pi_A\right|_{\mathcal V_A},
\end{equation*}
where $\Pi_A$ projects onto $\mathcal V_A$. The equivalence between
GMS and incompatibility of $\{\widetilde A_{a|x}\}$ holds for every
finite POVM family if and only if, for every ordered nontrivial
bipartition $S|T$ of $R$ and unit vector $\ket{\chi}\in\mathcal H_T$,
\begin{equation}\label{eq:support-criterion}
\dim\{u\in\mathcal H_S:u\otimes\ket{\chi}\in\mathcal V_R\}\leq1.
\end{equation}
In particular, every pure GME state of Schmidt rank two across $A|R$
satisfies Eq.~\eqref{eq:support-criterion}. Thus, for an untrusted qubit,
every pure GME state with any number of individually trusted parties
exhibits GMS for every incompatible finite POVM family at that qubit.
\end{theorem}

\begin{proof}
Let $d=\rank\rho_R$ and write the Schmidt decomposition
\begin{equation}\label{eq:schmidt}
\ket{\psi}=\sum_{i=0}^{d-1}\sqrt{p_i}\ket{i}\ket{\phi_i},
\end{equation}
with $p_i>0$, $\sum_i p_i=1$, and orthonormal Schmidt bases. The
assemblage depends only on $\widetilde A_{a|x}$. If this family is
jointly measurable, a parent POVM $\{G_\lambda\}$ on $\mathcal V_A$
gives an LHS decomposition with hidden operators
$R_\lambda=\Tr_{\mathcal V_A}[(G_\lambda\otimes\id_R)\proj{\psi}]$.

Suppose Eq.~\eqref{eq:support-criterion} holds and the assemblage
admits the decomposition in Eq.~\eqref{eq:one-nongms}. Positivity
implies that every marginal contribution is supported in $\mathcal V_R$.
For a nonzero product marginal $T^S_\mu\otimes R^T_\mu$ across
$AS|T$, where $T^S_\mu=\sum_a\tau^S_{a|x,\mu}$, choose a unit vector
$\ket{\chi}$ in the support of $R^T_\mu$. Then
$\operatorname{supp}(T^S_\mu)\otimes\operatorname{span}\{\ket{\chi}\}$
is contained in $\mathcal V_R$. Eq.~\eqref{eq:support-criterion}
forces $\rank T^S_\mu=1$. Since $0\preceq\tau^S_{a|x,\mu}\preceq T^S_\mu$,
\begin{equation*}
\tau^S_{a|x,\mu}=d(a|x,\mu)T^S_\mu,
\end{equation*}
with $d(a|x,\mu)$ a conditional probability distribution. Thus all
terms in Eq.~\eqref{eq:one-nongms} reduce to an LHS decomposition
$\sigma_{a|x}=\sum_\lambda d(a|x,\lambda)R_\lambda$.

Define the Schmidt isometry $V\ket{i}=\ket{\phi_i}$ and
$D=\operatorname{diag}(\sqrt{p_0},\ldots,\sqrt{p_{d-1}})$.
The steering map and its positive left inverse~\cite{Porto2026,Uola2015}
are
\begin{align*}
\mathcal E(M)&=VDM^{\mathsf T}DV^\dagger,\\
\mathcal L(T)&=[D^{-1}V^\dagger TVD^{-1}]^{\mathsf T},
\end{align*}
where the transpose is in the occupied Schmidt basis. Since
$\sigma_{a|x}=\mathcal E(\widetilde A_{a|x})$ and
$\mathcal L(\rho_R)=\id_{\mathcal V_A}$, the operators
\begin{equation}\label{eq:parent-from-lhs}
G_\lambda=[D^{-1}V^\dagger R_\lambda VD^{-1}]^{\mathsf T}
\end{equation}
form a parent POVM for the compressed family. This proves sufficiency.

For necessity, suppose Eq.~\eqref{eq:support-criterion} fails. Choose
a two-dimensional subspace $U\subset\mathcal H_S$ such that
$W=U\otimes\operatorname{span}\{\ket{\chi}\}\subset\mathcal V_R$.
The antilinear Schmidt map $J:u\mapsto(\bra{u}\otimes\id_R)\ket{\psi}$
is bijective from $\mathcal V_A$ onto $\mathcal V_R$. Hence
$K=J^{-1}(W)$ is a two-dimensional subspace of $\mathcal V_A$.
Choose two noncommuting binary projective measurements on $K$, and
extend both to $K^\perp$ in $\mathcal H_A$ by assigning a fixed outcome.
The compressed family is incompatible, since a parent POVM would
compress to a parent for the two projective measurements on $K$.

The effects are block diagonal with respect to $K\oplus K^\perp$.
Writing $\ket{\psi_K}=(\Pi_K\otimes\id_R)\ket{\psi}$ and
$\ket{\psi_\perp}=((\id_A-\Pi_K)\otimes\id_R)\ket{\psi}$,
the assemblage is the sum of the assemblages of these subnormalised
vectors. The first vector is product across $AS|T$, since its trusted
support lies in $W$. The second branch has a deterministic outcome
for both settings and is reproduced by an LHS model across $A|R$.
Their mixture therefore admits a biseparable realisation despite
incompatibility on $\mathcal V_A$.

Finally, if $d=2$ and Eq.~\eqref{eq:support-criterion} fails, then
$\mathcal V_R=U\otimes\operatorname{span}\{\ket{\chi}\}$, which
makes $\ket{\psi}$ product across $AS|T$, contradicting GME.
\end{proof}

For an untrusted qubit, GME implies $\mathcal V_A=\mathcal H_A$, so every incompatible finite POVM family generates GMS. At higher dimension, the criterion concerns incompatibility on the occupied support, not the full local space.

\paragraph*{Relation to the three-qubit classification:}
Every pure three-qubit GME state is related by invertible local
operators $L_A,L_B,L_C$ to a Greenberger--Horne--Zeilinger (GHZ)
or W state~\cite{DurVidalCirac2000}. Inverse filters on the trusted
sites $B,C$ leave a state proportional to
$(L_A\otimes\id_{BC})\ket{\Phi}$, where $\ket{\Phi}$ is the GHZ
or W representative. Its trusted Schmidt vectors are symmetric, so
Ref.~\cite{Porto2026} applies to the unchanged measurement family at
$A$. Successful trusted local filtering preserves biseparability,
with setting-independent success probability. GMS after filtering
therefore implies GMS before filtering.
The scope of Theorem~\ref{thm:puregme} extends beyond
states admitting such a symmetric representation. Consider
the four-qubit linear cluster state
\begin{equation*}
\ket{L_4}=
CZ_{AB}CZ_{BC}CZ_{CD}\ket{+}^{\otimes4},
\end{equation*}
with $A$ untrusted, where $CZ$ denotes the controlled-$Z$
gate. The graph-state cut-rank formula~\cite{Hein2004}
gives
\begin{equation*}
\SR_{AB|CD}=2,\qquad
\SR_{AC|BD}=\SR_{AD|BC}=4.
\end{equation*}
Permutation symmetry among $B,C,D$ would require these
three Schmidt ranks to coincide. Since invertible local
filters preserve Schmidt ranks across every bipartition,
$\ket{L_4}$ cannot be mapped to the permutation-symmetric
trusted class of Ref.~\cite{Porto2026} by such filters.
Nevertheless, every incompatible finite POVM family
at $A$ generates GMS by Theorem~\ref{thm:puregme}.

\begin{figure*}[!t]
\centering
\includegraphics[width=0.75\textwidth]{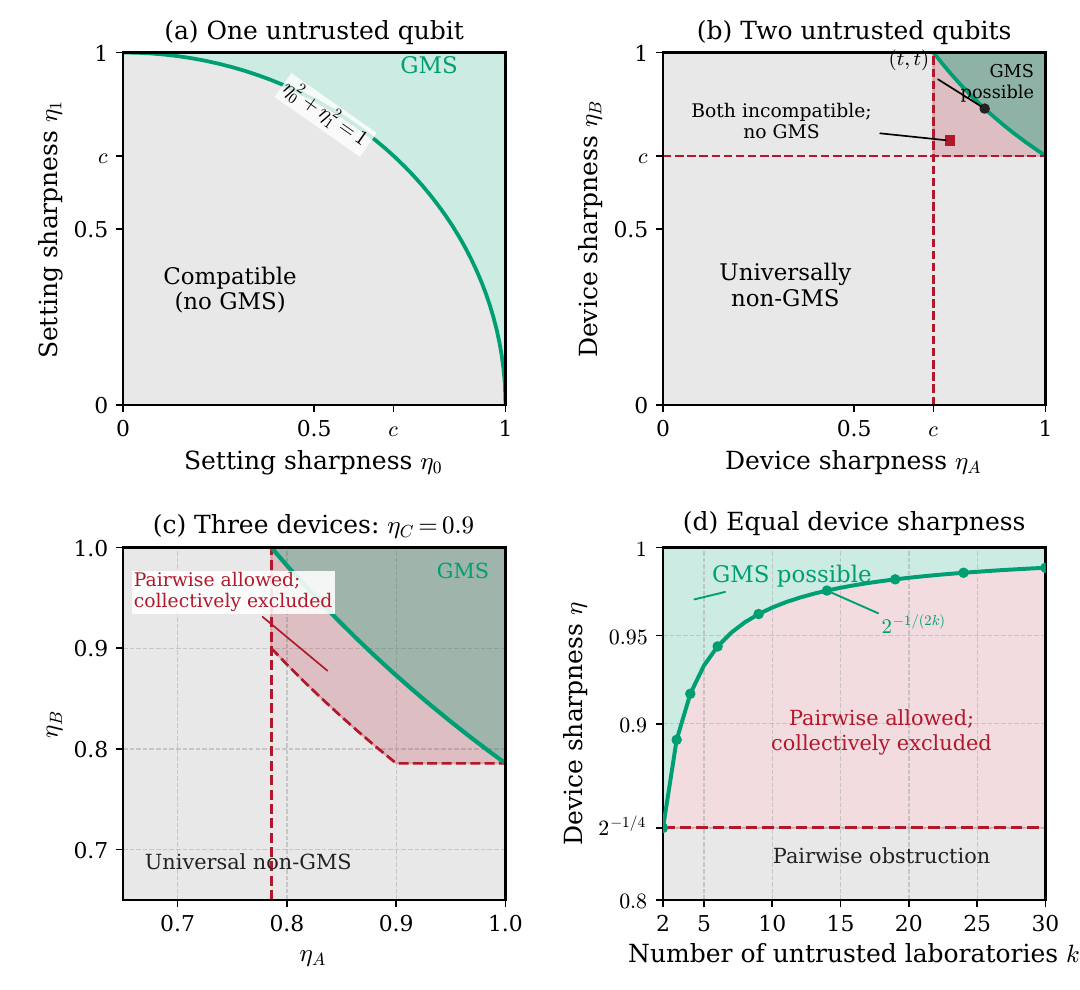}
\caption{\footnotesize Exact activation boundaries. (a) For pure GME states of Schmidt rank two across $A|R$, the one-qubit compatibility disk is the exact fixed-state boundary. (b) For two devices, $\eta_A\eta_B=c$ is the state-optimised boundary; $t=2^{-1/4}$ recovers Ref.~\cite{Porto2026}. (c) Three-device slice $\eta_C=0.9$, with the pairwise-allowed region and the smaller collective activation region. (d) Equal sharpness: the earlier pairwise obstruction is strictly weaker than the exact boundary $2^{-1/(2k)}$ for $k\ge3$.}
\label{fig:phase}
\end{figure*}

For any pure GME state of Schmidt rank two across $A|R$,
if the compressed measurements are two unbiased binary POVMs
along orthogonal Bloch directions on $\mathcal V_A$, with
sharpnesses $\eta_0$ and $\eta_1$, they demonstrate GMS if and only if
\begin{equation*}
\eta_0^2+\eta_1^2>1.
\end{equation*}
This fixed-state activation boundary is shown in
Fig.~\ref{fig:phase}(a). Theorem~\ref{thm:puregme}
applies, in particular, to every connected qubit graph
state and every nontrivial Dicke state, the latter
already being covered by Ref.~\cite{Porto2026}.

Theorem~\ref{thm:puregme} does not imply uniform
robustness against state noise. For example,
\begin{equation*}
\ket{\psi_\epsilon}=
\sqrt{1-\epsilon}\ket{000}
+\sqrt{\epsilon}\ket{111},
\qquad 0<\epsilon<1,
\end{equation*}
is GME for every such $\epsilon$, while its trace distance
from $\ket{000}$ is $\sqrt{\epsilon}$. For any fixed
finite POVM family, the resulting assemblage approaches
a non-GMS assemblage as $\epsilon\to0$. Hence, no
state-independent positive certification margin is
guaranteed for witnesses with a fixed norm bound.
The noise thresholds in Sec.~\ref{sec:robust} concern
fixed states and measurement configurations.

\paragraph*{Counterexample at Schmidt rank three:}

The support criterion in Theorem~\ref{thm:puregme} distinguishes
pure GME states even at fixed Schmidt rank. Consider the following
rank-three example with a qutrit $A$ and two individually trusted
qubits $B,C$:
\begin{equation*}
\ket{\psi_3}_{ABC}=
\frac{\ket{000}+\ket{101}+\ket{210}}{\sqrt{3}}.
\end{equation*}
The Schmidt ranks across $A|BC$, $B|AC$ and $C|AB$ are
$3$, $2$ and $2$, respectively. Thus, the state is GME
and $\rho_A=\id_3/3$ has full rank. At $A$, consider
the binary POVMs
\begin{equation*}
M_{a|x}=\frac{\id_2+aP_x}{2}\oplus\frac12,
\qquad P_0=X,\quad P_1=Z,
\end{equation*}
where $a=\pm1$ and the qubit block acts on
$\operatorname{span}\{\ket{0},\ket{1}\}$. These POVMs
are incompatible, since compressing a hypothetical
parent POVM to the qubit subspace would give a parent
POVM for the noncommuting projective measurements
$X$ and $Z$.

The resulting assemblage, however, can be reproduced
using the biseparable state
\begin{equation*}
\rho_{\mathrm{BS}}=
\frac23\proj{\chi}+\frac13\proj{210},
\qquad
\ket{\chi}=
\frac{\ket{000}+\ket{101}}{\sqrt2}.
\end{equation*}
Both pure components are product across $B|AC$.
Since the effects $M_{a|x}$ are block diagonal with
respect to
$\operatorname{span}\{\ket{0},\ket{1}\}
\oplus\operatorname{span}\{\ket{2}\}$,
the coherences between the two blocks do not contribute
to the trusted conditional operators. Hence, for every
$a,x$,
\begin{align*}
&\Tr_A[(M_{a|x}\otimes\id_{BC})\proj{\psi_3}]\\
&\qquad=
\Tr_A[(M_{a|x}\otimes\id_{BC})\rho_{\mathrm{BS}}].
\end{align*}
The assemblage is therefore non-GMS.

Unlike the rank-two support in the proof of
Theorem~\ref{thm:puregme}, the rank-three trusted support
contains a two-dimensional subspace with a fixed state
of $B$. The incompatible measurements act within this
subspace and cannot exclude separability across $B|AC$.
This violates Eq.~\eqref{eq:support-criterion} for $S=C$, $T=B$
and $\ket{\chi}=\ket{0}_B$. Rank three itself is not an obstruction:
for the pure state $[\ket{0}_A\ket{00}_{BC}+\ket{1}_A(\ket{01}_{BC}+
\ket{10}_{BC})/\sqrt2+\ket{2}_A\ket{11}_{BC}]/\sqrt3$, the trusted
support is the symmetric subspace of two qubits. Its intersection
with $\mathcal H_S\otimes\operatorname{span}\{\ket{\chi}\}$ is the
line spanned by $\ket{\chi}\otimes\ket{\chi}$ for either cut
orientation. Theorem~\ref{thm:puregme} therefore guarantees
activation for every incompatible compressed family. More generally, if the two
trusted systems are qubits and $\dim\mathcal V_R=3$, write
$\mathcal V_R=\ket{\phi}^{\perp}$ with $\ket{\phi}\in\mathbb C^2\otimes\mathbb C^2$.
A two-dimensional subspace $\mathcal H_S\otimes\operatorname{span}\{\ket{\chi}\}$
lies in $\mathcal V_R$ if and only if
$(I_S\otimes\bra{\chi})\ket{\phi}=0$. Such a nonzero $\ket{\chi}$ exists
if and only if $\ket{\phi}$ has Schmidt rank one across $S|T$. The same
argument applies with $S$ and $T$ interchanged. Thus, for a pure GME state
with this three-dimensional trusted support, every incompatible measurement
family on the occupied untrusted support generates GMS if and only if the
normal vector $\ket{\phi}$ is entangled. In the two examples above, the normal
vectors are a product vector and the two-qubit singlet, respectively.

Theorem~\ref{thm:puregme} requires purity. Mixed GME states can admit LHS models
across certain bipartitions~\cite{Augusiak2018}.
Characterising mixed states that generate GMS with every
incompatible finite qubit POVM family remains open.

\subsection{Collective measurement activation}\label{sec:universal}
Write $c=1/\sqrt2$ and $\Lambda_U=\prod_{j\in U}\eta_j^{\max}$. Joint measurability at any one site excludes GMS, but local incompatibility at every site does not decide whether the devices can certify GME together. We determine the exact condition for the existence of an activating state. The converse is stronger than a witness bound: it constructs a biseparable explanation of all conditional operators simultaneously.

\begin{theorem}[Exact collective activation boundary]\label{thm:product}
Let $n\ge3$ and $1\le k<n$ laboratories be untrusted, with measurements of the finite-dimensional block form in Eq.~\eqref{eq:block-pauli}. Suppose every trusted local dimension is at least two. There exists a shared state generating GMS with these fixed measurement families if and only if
\begin{equation}\label{eq:hyperbola}
\Lambda_U=\prod_{j\in U}\eta_j^{\max}>c.
\end{equation}
For $\Lambda_U\le c$, every assemblage has a biseparable realisation, without dimension restrictions on the alternative untrusted laboratories.
\end{theorem}
\begin{proof}
Consider first one qubit block per untrusted site, and set
$u=\prod_j\eta_j$. Each effect is an average of a sharp Pauli effect
with its outcome label multiplied by an independent sign $S_j$,
where $\Pr(S_j=s)=(1+s\eta_j)/2$. The parity $\prod_jS_j$ has mean $u$
and probabilities $(1\pm u)/2$. The key observation is that the sign
distributions conditioned on the two parities can be coupled on edges
of the binary cube (Lemma~\ref{lem:parity}). To see why, first couple
the first coordinates. If they agree, the remaining coordinates must
have opposite parity and the argument is iterated. If they disagree,
the remaining coordinates have the same conditional law and may be
chosen identically. This preserves the two marginals by independence;
zero-probability conditional branches can be omitted.

For two devices this coupling has a simple form. The positive-parity signs are $(+,+)$ and $(-,-)$; the negative-parity signs are $(+,-)$ and $(-,+)$. Every pair consisting of one sign string from each class differs at one coordinate, so the product of the two conditional distributions is already a valid edge coupling. For example, at $\eta_A=\eta_B=3/4$ the positive and negative parity probabilities are $25/32$ and $7/32$. The conditional probabilities within the positive class are $49/50$ and $1/50$, and those within the negative class are $1/2$ and $1/2$. The edge joining $(+,+)$ to $(+,-)$ has coupling weight $49/100$; conditional on that edge, the sign at $A$ is fixed and the sign at $B$ has mean $25/32-7/32=9/16=\eta_A\eta_B$. The other three edges concentrate the same magnitude of sharpness at one site, with the signs determined by the corresponding endpoints.

Each edge joins opposite parities and differs at precisely one site
$r$. Combining the two endpoints with their original parity weights
leaves deterministic outcome relabellings at every $j\ne r$ and one
random sign of mean $\pm u$ at $r$. The resulting operator identity,
Eq.~\eqref{eq:noise-concentration}, is a convex decomposition of the
entire product POVM, with weights independent of the state, settings
and outcomes. If $u\le c$, the exceptional site has a joint parent
measurement: for an edge sign $e=\pm1$ its effects are
\begin{equation*}
G_{s,t}^{(r)}=\frac{I+eu(sP_0^{(r)}+tP_1^{(r)})}{4},\quad s,t=\pm1.
\end{equation*}
Positivity follows from orthogonality of the two Pauli directions.
For any input state, recording the parent outcome in a classical
register at $r$ and retaining the conditional state on the complement
produces a realisation separable across $r|\bar r$. The deterministic
response at $r$ and the sharp relabelled measurements elsewhere reproduce
that edge component. Convex mixing of these physical realisations gives
a biseparable explanation of the full assemblage; no constraint is imposed
on its alternative untrusted dimensions. Appendix~\ref{app:mermin} gives
the explicit identity and conditional-state construction.

For achievability, the GHZ state with equatorial measurements gives the Mermin-type functional $\mathcal M_n=2^{n-1}\prod_j\eta_j$ while arbitrary biseparable quantum realisations satisfy $|\mathcal M_n|\le\sqrt2\,2^{n-2}$ (Appendix~\ref{app:many-ghz}). Violation occurs precisely above $c$. Block-diagonal effects see only the classical mixture of occupied block sectors; a sector with a one-dimensional block is already compatible. Maximising over the qubit blocks gives the stated bound, and embedding GHZ in maximising blocks proves achievability.
\end{proof}

\subsection{Collective noise budget and the fully DI limit}\label{sec:many}
Fig.~\ref{fig:phase}(b--d) illustrates the collective boundary. Eq.~\eqref{eq:hyperbola} recovers the asymmetric two-device threshold, and for $k\ge3$ shows that the interval
\begin{equation}\label{eq:pairwise-gap}
2^{-1/4}<\eta\le2^{-1/(2k)}
\end{equation}
is universally non-GMS although every pair admits activation with a suitable state. This is a state-optimised statement about different trust configurations, not a claim about simultaneous pairwise steering of one fixed state. For example, three devices with $\eta=0.88$ have pair product $0.7744>c$ but collective product $0.681472<c$. For two devices the maximal CHSH score is $2\sqrt2\eta_A\eta_B$~\cite{Ghosh2025}; nonviolation alone cannot establish a GMS converse.

For positive sharpnesses the exact collective condition is the additive constraint
\begin{equation}\label{eq:noise-budget-general}
\sum_{j\in U}-\ln\eta_j^{\max}<\frac{\ln2}{2}.
\end{equation}
Equal sharpness gives $\eta_{\rm crit}(k)=2^{-1/(2k)}$ and
\begin{equation}\label{eq:scaling-general}
1-\eta_{\rm crit}(k)=\frac{\ln2}{2k}+O(k^{-2}).
\end{equation}
At a fixed $0<\eta<1$, the number of untrusted laboratories must satisfy $k<\ln2/(-2\ln\eta)$. Increasing the number of trusted sites does not relax this measurement constraint.

\begin{corollary}[Fully device-independent limit]\label{cor:fullydi}
For $k=n\ge3$, the same product condition is necessary and sufficient for certification of GME against biseparable quantum realisations using these measurement families.
\end{corollary}
The effect decomposition remains valid when the trusted system is absent and the assemblage reduces to probabilities. The same Mermin bound establishes achievability above threshold. This concerns exclusion of biseparable quantum models, not arbitrary Svetlichny hybrid models, and makes no claim about secret-key rates.

\paragraph*{A fixed measurement frame.} The state-optimised boundary does not imply activation for every fixed state. For the three-vertex star with its two leaves untrusted, the $X,Y$ frame is locally equivalent to $Z,X$ on a GHZ state. At $\eta_A=\eta_B=27/32$, the product sharpness is $729/1024>c$, yet the entire assemblage has a biseparable realisation. The same frame certifies GMS at unit sharpness. Appendix~\ref{app:fixed-frame} gives the explicit construction, distinguishing a device-imposed obstruction from a failure to attain the device boundary with a particular resource.

\section{Graph states attaining the universal boundary}\label{sec:graphs}

Theorem~\ref{thm:product} determines what the measurement devices can achieve, but not which state or frame attains the boundary. The fixed-frame counterexample in Appendix~\ref{app:fixed-frame} demonstrates the distinction. We first derive a general stabiliser certificate under arbitrary partial trust, then identify graph resources that satisfy its conditions. Vertices are labelled from zero.
For a simple graph $G=(V,E)$ with $n=|V|$, the graph state
and its stabiliser generators are given by

\begin{align}\label{eq:graph}
\ket G&=\prod_{(i,j)\in E}CZ_{ij}\ket{+}^{\otimes n},\\
K_i&=X_i\prod_{j\in N(i)}Z_j,\nonumber
\end{align}
where $N(i)$ denotes the neighbourhood of vertex $i$.
Let $\Gamma$ be the adjacency matrix of $G$. The Schmidt
rank across a bipartition $S|\bar S$ is given by the
cut-rank formula~\cite{Hein2004}
\begin{equation}\label{eq:cut-rank}
\SR_{S|\bar S}(\ket G)
=2^{\rank_{\FF_2}(\Gamma_{S,\bar S})},
\end{equation}
where $\Gamma_{S,\bar S}$ is the corresponding submatrix
of $\Gamma$. It follows that $\ket G$ is GME if and only
if $G$ is connected. Local complementation corresponds
to local Clifford transformations~\cite{VanDenNest2004},
which preserve GMS when the state and measurement
observables are transformed accordingly.

\subsection{Robust certification for arbitrary trust allocations}
For every context $\boldsymbol x\in\{0,1\}^k$, suppose a stabiliser exists with the chosen local anticommuting Pauli factors at $U$ and signed trusted string $P_{\boldsymbol x}^R$. The binary observables $D_{j,x}$ in a competing model are arbitrary Hermitian contractions. Choose independent trusted-only stabilisers $Q_1,\ldots,Q_r$, and let
\begin{align}\label{eq:defects}
D_R&=\sum_{j=1}^r(1-\langle Q_j\rangle),\\
\Pi&=\prod_{j=1}^r\frac{I+Q_j}{2},\qquad p_\Pi=\Tr(\Pi\rho_R).\nonumber
\end{align}
Define the scores
\begin{align}
B_G&=2^{-k}\sum_{\boldsymbol x}\left\langle\bigotimes_{j\in U}D_{j,x_j}\otimes P_{\boldsymbol x}^R\right\rangle,\\
W_G&=2^{-k}\sum_{\boldsymbol x}\left\langle\bigotimes_{j\in U}D_{j,x_j}\otimes P_{\boldsymbol x}^R\Pi\right\rangle.
\end{align}
Each trusted cut $S|T$ is required to satisfy one of two conditions: (i) two selected checks anticommute on $S$; (ii) all selected checks commute on $S$, but at least half of the witness contexts locally anticommute with some check. In either case the same local commutation parity occurs on $T$ because the full trusted strings commute. These conditions depend only on the chosen Pauli strings and the trust allocation.

\begin{theorem}[Robust trusted-cut inequalities]\label{thm:robustgeneral}
Under these conditions, every biseparable realisation obeys
\begin{align}
B_G-(1-c)D_R&\le c,\label{eq:penalty-general-k}\\
W_G&\le c,\label{eq:projected-general-k}\\
W_G-(2c-1)p_\Pi&\le1-c.\label{eq:affine-general-k}
\end{align}
The first two scores use at most $2^k+r$ and $2^{k+r}$ correlators respectively. The affine bound additionally requires the trusted projector expectation (at most $2^r-1$ nonidentity correlators). For the ideal graph state with the chosen unsharp measurements, $B_G=W_G=\prod_{j\in U}\eta_j$, $D_R=0$, $p_\Pi=1$. All three witnesses attain the universal boundary of Theorem~\ref{thm:product}.
\end{theorem}
\begin{proof}
The scores and the right-hand sides of the three inequalities are
affine in the assemblage. It is therefore enough to bound a product
state across an arbitrary nontrivial bipartition $L|H$ of the complete
set of laboratories. Any sign of a stabiliser is included in one of its
local factors. Write the context operator as
$O_{\boldsymbol x}=O_{\boldsymbol x,L}\otimes O_{\boldsymbol x,H}$,
where the local factors are Hermitian contractions. Write each trusted
check as $Q_j=Q_{j,L}\otimes Q_{j,H}$, extending it by identities on
untrusted systems. Because the trusted context strings commute with
all $Q_j$, $[O_{\boldsymbol x},\Pi]=0$. Thus, for every context,
$|\langle O_{\boldsymbol x}\Pi\rangle|\le p_\Pi$.

\emph{Cuts leaving the trusted subsystem intact:}
Assume $R\subseteq H$, and choose $j\in U\cap L$. Fix all inputs other
than $x_j$, and denote the two resulting contexts by $\boldsymbol x$ and
$\boldsymbol x'$. Their intended untrusted Pauli strings anticommute
because only the factor at $j$ changes. Commutation of the full
stabilisers therefore requires
$\{P^R_{\boldsymbol x},P^R_{\boldsymbol x'}\}=0$.
On $H$, the untrusted factor $F_H$ is the same contraction in both
contexts. For real $a,b$,
\begin{equation*}
\|F_H\otimes(aP^R_{\boldsymbol x}+bP^R_{\boldsymbol x'})\|
\le\sqrt{a^2+b^2}.
\end{equation*}
Consequently the two local expectations on $H$ have squared sum at
most one. Each expectation on $L$ has magnitude at most one, so the
sum of the two product correlations is at most $\sqrt2$. There are
$2^{k-1}$ disjoint pairs of this form, giving $B_G\le c$.
The projector $\Pi$ acts entirely on $H$ and commutes with the two
context operators. Conditioning the state on $H$ on the projector
success event gives the same bound, multiplied by its probability:
$W_G\le cp_\Pi$. This includes the zero-probability case by continuity.

\emph{Cuts splitting the trusted subsystem: condition (i).}
Let $S=R\cap L$ and $T=R\cap H$ be nonempty. Choose indices $i,j$ such
that the restrictions of $Q_i,Q_j$ anticommute on $S$, hence also on $T$.
For either side $X\in\{L,H\}$ define
\begin{equation*}
\boldsymbol q_X=(\langle Q_{i,X}\rangle,
\langle Q_{j,X}\rangle,\langle \mathrm{i}Q_{i,X}Q_{j,X}\rangle).
\end{equation*}
The three operators are pairwise anticommuting Hermitian involutions,
so $\|\boldsymbol q_X\|_2\le1$. Factorisation across the cut gives
\begin{align*}
\langle Q_i\rangle+\langle Q_j\rangle&\le1,\\
\langle Q_i\rangle+\langle Q_j\rangle+\langle Q_iQ_j\rangle
&=q_{L,1}q_{H,1}+q_{L,2}q_{H,2}-q_{L,3}q_{H,3}\\
&\le1,
\end{align*}
by Cauchy--Schwarz (cf.~Ref.~\cite{LiGraph2026}). The first bound implies
$D_R\ge1$. The second implies
\begin{equation*}
p_\Pi\le\left\langle\frac{(I+Q_i)(I+Q_j)}4\right\rangle\le\frac12,
\end{equation*}
since the full projector is a subprojector of the two-check sector.
It follows that $B_G\le1\le c+(1-c)D_R$ and
$W_G\le\min(p_\Pi,1/2)$.

\emph{Cuts splitting the trusted subsystem: condition (ii).}
For each anticommuting context choose a check $Q_j$ witnessing local
anticommutation. Put $a=\langle Q_{j,L}\rangle$ and
$b=\langle Q_{j,H}\rangle$. The local norm bound for a Hermitian
contraction anticommuting with an involution gives
$|\langle O_{\boldsymbol x,L}\rangle|\le\sqrt{1-a^2}$ and the analogous
bound on $H$. Therefore
\begin{equation*}
|\langle O_{\boldsymbol x}\rangle|
\le\sqrt{(1-a^2)(1-b^2)}\le1-|ab|
\le1-\langle Q_j\rangle\le D_R.
\end{equation*}
At least half of the contexts satisfy this bound, and every context
has magnitude at most one. Hence
$B_G\le\min(1,(1+D_R)/2)\le c+(1-c)D_R$.

For the projected score, all check restrictions commute locally. A local syndrome is the list of eigenvalues of these commuting checks on one side of the cut. To illustrate the relevant mechanism, take a single check with restrictions $Z$ on both sides. The positive global sector consists of the two matching local labels, $(+,+)$ and $(-,-)$. A context with $X$ on both sides commutes with the global check but interchanges these two sectors. Its projected expectation therefore depends on coherence between different matching labels. For a product state across the cut, this coherence is constrained by the local probabilities of the two labels, even after the projection. The following argument extends this observation to any number of checks.

Let $E_g,F_g$ be the local joint spectral projectors on $L,H$,
respectively, with eigenvalue labels $g\in\mathbb F_2^r$, choosing the
signs so that the positive global syndrome requires matching labels.
Absent syndromes have zero projectors. Then
$\Pi=\sum_g E_g\otimes F_g$ (identities on untrusted systems are implicit).
For a pure product state $\ket\ell\ket h$, define
$\ket{\ell_g}=E_g\ket\ell$, $\ket{h_g}=F_g\ket h$,
$p_g=\|\ell_g\|^2$, $q_g=\|h_g\|^2$ and $t_g=\sqrt{p_gq_g}$.
The projected vector is $\sum_g\ket{\ell_g}\ket{h_g}$, so that
$p_\Pi=\sum_g t_g^2$ and $\sum_g t_g\le1$.

Let $\delta_j(\boldsymbol x)$ be the local anticommutation bit between
$O_{\boldsymbol x}$ and $Q_j$ on either side of the cut. A context
shifts the syndrome labels by $\delta(\boldsymbol x)$ on both sides.
For $\delta\ne0$, the contraction bound gives
\begin{align*}
|\langle O_{\boldsymbol x}\Pi\rangle|
&\le\sum_g
\left|\langle\ell_{g\oplus\delta}|O_{\boldsymbol x,L}|\ell_g\rangle\right|
\left|\langle h_{g\oplus\delta}|O_{\boldsymbol x,H}|h_g\rangle\right|\\
&\le\sum_g t_gt_{g\oplus\delta}
\le\left(\sum_g t_g\right)^2-\sum_g t_g^2\\
&\le 1-p_\Pi.
\end{align*}
The middle inequality uses $g\oplus\delta\ne g$: the sum is a subset
of the nonnegative off-diagonal terms of the squared sum. Combining
this with the universal bound $p_\Pi$, and averaging at least half
nonzero-shift contexts with the remaining contexts, yields
\begin{equation*}
W_G\le\tfrac12\left[p_\Pi+\min(p_\Pi,1-p_\Pi)\right]
=\min(p_\Pi,1/2).
\end{equation*}
A mixed product state can be decomposed into pure product states, so
the bounds in affine form apply to it as well.

\emph{Combination of cuts.}
All cuts obey the penalty bound. The projected bound follows because
$cp_\Pi\le c$ and $\min(p_\Pi,1/2)\le c$. The affine function
$f(p)=(2c-1)p+1-c$ majorises both $cp$ and $\min(p,1/2)$ on $0\le p\le1$.
Thus each product term, and by convexity each biseparable realisation,
obeys Eqs.~\eqref{eq:penalty-general-k}--\eqref{eq:affine-general-k}.
For the ideal graph state, $D_R=0$, $p_\Pi=1$ and each context
contributes the product of the local sharpnesses. All three bounds are
attained at the non-GMS activation boundary of Theorem~\ref{thm:product}.
\end{proof}

For the two-site applications below, use the unnormalised conventions $\mathcal B_G=4B_G$ and $\mathcal W_G=4W_G$. The first two inequalities reduce to
\begin{align}
\mathcal B_G-(4-2\sqrt2)D_R&\le2\sqrt2,\label{eq:penalty}\\
\mathcal W_G&\le2\sqrt2.\label{eq:projected-general}
\end{align}
If each $\langle Q_j\rangle\ge1-\epsilon$, the penalty test certifies GMS for $\mathcal B_G>2\sqrt2+(4-2\sqrt2)r\epsilon$. For cycles $C_n$ ($n\ge5$), the $n-4$ trusted generators give a penalty witness with $n$ correlators; the triangular prism needs one check (Appendix~\ref{app:cycle-derivation}).

\subsection{Leaf graphs and encoded GHZ states}\label{sec:leaf}

\begin{figure*}[!t]
\centering
\includegraphics[width=0.75\textwidth]{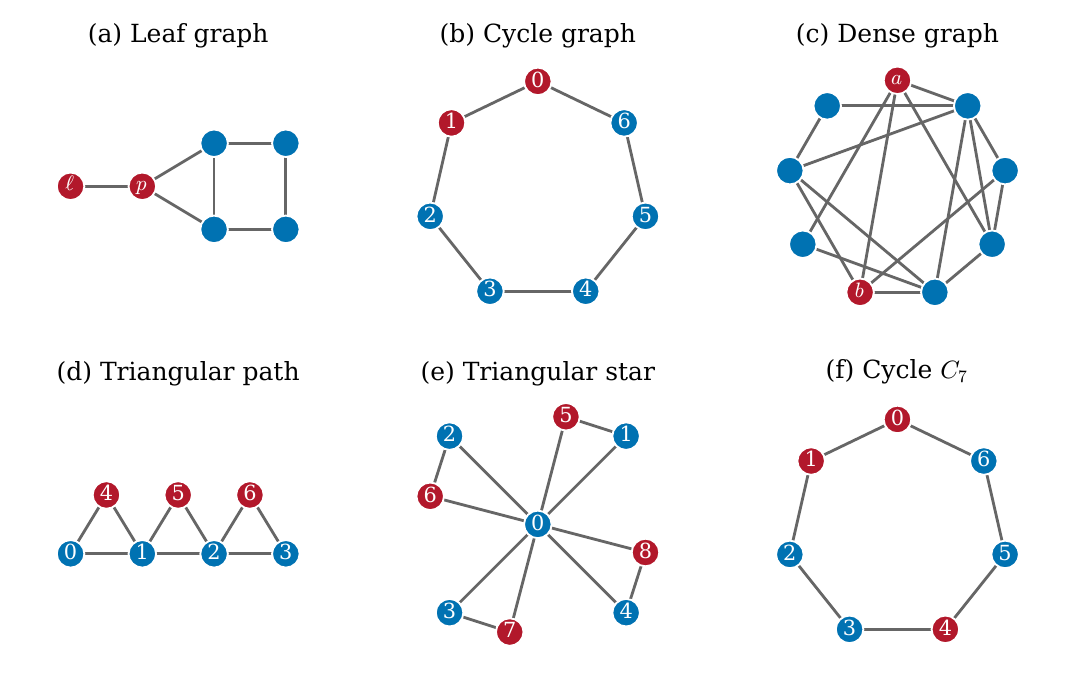}
\caption{\footnotesize Graph-state resources attaining the universal
measurement boundary.
(a) A leaf and its neighbouring vertex (red) encode
a GHZ state with a logical qubit distributed among the
trusted vertices (blue), as in Proposition~\ref{prop:leaf}.
(b) The direct construction for $C_n$ with $n\geq5$ uses
adjacent untrusted vertices and a stabiliser certificate valid across
all bipartitions. The shorter cycles $C_3$ and $C_4$ attain the
boundary via the leaf construction (Corollary~\ref{cor:allcycles}).
(c) Schematic representation of a dense graph with a
designated pair of untrusted vertices, as considered in
Proposition~\ref{thm:random}. The depicted graph is illustrative
and is not asserted to satisfy the asymptotic criterion. Panels (d)--(f) show the triangular path, triangular star and three-untrusted-vertex seven-cycle constructions.}
\label{fig:graphs}
\end{figure*}

A leaf interacts with the rest of the graph through a single
neighbour. This structure allows the leaf and its neighbour to
play the two untrusted roles of the GHZ construction, with the
remaining vertices supporting an encoded trusted qubit. The
encoding is useful only if biseparable explanations that split
these remaining vertices can also be excluded. The construction
in Fig.~\ref{fig:graphs}(a) meets both requirements.

\begin{proposition}[Leaf-graph saturation]\label{prop:leaf}
Let $G$ be a connected $n$-vertex graph with $n\geq3$ and
a leaf $\ell$ adjacent to $p$. Treat $A=\ell$ and $B=p$
as untrusted and all remaining vertices as individually
trusted. There exist orthogonal Pauli measurement pairs
at $A$ and $B$ for which the assemblage demonstrates GMS
if and only if
\begin{equation}\label{eq:leafthreshold}
\eta_A\eta_B>\frac{1}{\sqrt{2}}.
\end{equation}
\end{proposition}

\begin{proof}
Let $R=V\setminus\{\ell,p\}$, $H=G[R]$, and
$N=N_G(p)\cap R$. The graph state can be written as
\begin{equation}\label{eq:encoded-ghz}
\ket G=
\frac{\ket{+}_A\ket{0}_B\ket u_R+
\ket{-}_A\ket{1}_B\ket v_R}{\sqrt{2}},
\end{equation}
where $\ket u=\ket H$ and $\ket v=Z_N\ket H$, with
$Z_N=\prod_{j\in N}Z_j$. Since $G$ is connected and
$n\geq3$, we have $N\neq\varnothing$. A nonidentity
$Z$ string has zero expectation in a graph state,
so $\braket{u}{v}=0$. The states $\ket u$ and $\ket v$
thus encode a logical qubit in $R$.

Choose the Pauli axes $P_0=Y_A$, $P_1=Z_A$,
$Q_0=X_B$, and $Q_1=Y_B$. The corresponding unsharp
POVMs are given by Eq.~\eqref{eq:pauli}, with measured
observables $\eta_A P_x$ and $\eta_B Q_y$.
For sharp measurements, the normalised conditional
states of $R$ belong to two mutually unbiased logical
bases,
\begin{equation}\label{eq:logical}
\ket{q_\pm}=\frac{\ket u\pm\ket v}{\sqrt{2}},
\qquad
\ket{r_\pm}=\frac{\ket u\pm i\ket v}{\sqrt{2}}.
\end{equation}
The conditional states for each setting and outcome
are
\begin{equation*}
\begin{aligned}
\ket{\phi_{ab|00}}&=\ket{r_{ab}},&
\ket{\phi_{ab|01}}&=\ket{q_{ab}},\\
\ket{\phi_{ab|10}}&=\ket{q_{ab}},&
\ket{\phi_{ab|11}}&=\ket{r_{-ab}}.
\end{aligned}
\end{equation*}
Let $\Pi_{ab|xy}=\proj{\phi_{ab|xy}}$ and define
the assemblage functional
\begin{equation}\label{eq:projectorF}
\F(\sigma)=
\sum_{x,y,a,b}\Tr(\Pi_{ab|xy}\sigma_{ab|xy}).
\end{equation}
Independent local outcome randomisation changes the parity
of the sharp outcomes by a sign of mean $\eta_A\eta_B$.
The probability of the correct logical ray is therefore
$(1+\eta_A\eta_B)/2$ in each of the four contexts, giving
\begin{equation}\label{eq:leafscore}
\F_G(\eta_A,\eta_B)=2+2\eta_A\eta_B.
\end{equation}
The overlaps between the logical bases constrain
biseparable realisations across cuts that leave $R$
intact, while the Schmidt spectra of the logical states
constrain realisations across cuts that split $R$.
As shown in Appendix~\ref{app:leafbound}, every
non-GMS assemblage satisfies
\begin{equation}\label{eq:leafbound}
\F_{\mathrm{non\text{-}GMS}}\leq2+\sqrt{2}.
\end{equation}
Comparison of Eqs.~\eqref{eq:leafscore}
and~\eqref{eq:leafbound} establishes sufficiency in
Eq.~\eqref{eq:leafthreshold}. Necessity follows from
Theorem~\ref{thm:product}.
\end{proof}

\begin{corollary}[Local-Clifford orbit closure]\label{cor:lc}
Proposition~\ref{prop:leaf} extends to every connected
graph whose local-complementation orbit contains a
graph with a leaf, with the measurement axes transformed
by the corresponding local Clifford unitaries.
\end{corollary}

Proposition~\ref{prop:leaf} applies to every tree with
at least three vertices, including linear cluster chains
and star graphs. The existence of a leaf representative under local complementation
is the weight-two case of the local minimum-degree characterisation
of Ref.~\cite{HoyerMhallaPerdrix2006}.

\begin{proposition}[Weight-two stabilisers and leaf representatives]
\label{prop:weighttwo}
For any connected graph $G$, the graph-state stabiliser
contains an element of Pauli weight two if and only if
the local-complementation orbit of $G$ contains a graph
with a degree-one vertex.
\end{proposition}

The equivalence is proved in Appendix~\ref{app:weight-two}.
Together with Corollary~\ref{cor:lc}, it identifies the
graph states covered by the leaf construction up to
local Clifford equivalence. The longer cycles ($n\geq5$) considered in
Sec.~\ref{sec:cycles} attain the universal boundary
without a weight-two stabiliser.

\subsection{Two-site specialisation}\label{sec:stabcut}
For $U=\{A,B\}$, write the four context stabilisers as
\begin{equation}\label{eq:stab-four}
T_{xy}=A_x\otimes B_y\otimes P_{xy}\in\operatorname{Stab}(\ket G),\quad x,y\in\{0,1\}.
\end{equation}
The unnormalised score and its ideal-state value are
\begin{align}
\mathcal B_G&=\sum_{x,y,a,b}ab\,\Tr[P_{xy}\sigma^R_{ab|xy}],\label{eq:stab-score}\\
\mathcal B_G^Q&=4\eta_A\eta_B.\label{eq:stab-quantum}
\end{align}
The context-pair argument in Theorem~\ref{thm:robustgeneral} gives
\begin{equation}\label{eq:stab-hybrid}
\mathcal B_G\le2\sqrt2
\end{equation}
for product contributions across $A|BR$, $B|AR$ or $AB|R$, without any trusted-marginal assumption. To handle the remaining cuts, use the trusted-only subgroup
\begin{equation}\label{eq:trusted-kernel}
\mathcal K_R=\{Q\in\operatorname{Stab}(\ket G):Q|_{AB}=\id_{AB}\}.
\end{equation}

\begin{lemma}[Two-site trusted-cut certificate]\label{lem:trusted-cut}
Suppose Eq.~\eqref{eq:stab-four} holds and $\Tr(Q\rho_R)=1$ for every $Q\in\mathcal K_R$. For each nontrivial trusted bipartition $R=S\sqcup T$, suppose either (i) two members of $\mathcal K_R$ have anticommuting restrictions on $S$~\cite{Baccari2020,MakutaAugusiak2021}, or (ii) all these restrictions commute but one member anticommutes locally with at least one $P_{xy}$. Then $\mathcal B_G\le2\sqrt2$ for every biseparable realisation.
\end{lemma}
\begin{proof}
Choose an independent generating set of $\mathcal K_R$. Under (i), some pair of generators anticommutes locally. Under (ii), $P_{00}P_{01}P_{10}P_{11}=e^{i\theta}Q'$ for some $Q'\in\mathcal K_R$, so the local anticommutation parity of any check summed over the four contexts is even. If one member anticommutes locally with a context, at least one generator does; that generator anticommutes with at least two contexts. Both cases thus meet the conditions of Theorem~\ref{thm:robustgeneral}. Since $D_R=0$, its penalty bound gives the stated result. The criterion is sufficient, not necessary.
\end{proof}

\subsection{Cycle graphs and other leafless resources}
\label{sec:cycles}

All cycle graphs attain the universal boundary, but the mechanism
depends on the cycle length. The cases $n=3,4$ follow from the leaf
construction up to local Clifford equivalence, as shown in
Corollary~\ref{cor:allcycles}. Here we develop the direct construction
for $n\geq5$, where neither a degree-one vertex nor a weight-two
stabiliser exists [Fig.~\ref{fig:graphs}(b)]. The graph states are
\begin{equation}\label{eq:cycle-state}
|C_n\rangle=
\prod_{j=0}^{n-1}CZ_{j,j+1\pmod n}
|+\rangle^{\otimes n},
\qquad n\geq5,
\end{equation}
with stabiliser generators
$K_j=Z_{j-1}X_jZ_{j+1}$, where the vertex indices
are taken modulo $n$. Choose adjacent untrusted
vertices $A=0$, $B=1$, with the measurement pair
$(X,Y)$ at each site.

\begin{corollary}[Exact activation for cycle graph states]
\label{cor:allcycles}
Every cycle graph $C_n$ with $n\geq3$ admits a choice of two
untrusted vertices and orthogonal Pauli measurement pairs for which
GMS is demonstrated if and only if $\eta_A\eta_B>1/\sqrt{2}$.
For $n\geq5$, adjacent vertices with the above $X,Y$ pairs
attain this boundary.
\end{corollary}

\begin{proof}
For $n=3$, local complementation at any vertex gives a three-vertex
path, so Corollary~\ref{cor:lc} applies. For $n=4$,
$K_0K_2=X_0X_2$ has weight two; Proposition~\ref{prop:weighttwo}
and Corollary~\ref{cor:lc} give a saturating choice of vertices and
axes. For $n\geq5$ we use the direct construction below.

To construct the four witness strings, write a stabiliser as
$T(\boldsymbol{s})=\prod_jK_j^{s_j}$, with $s_j\in\mathbb F_2$.
Up to a phase, its Pauli factor at vertex $j$ is
$X_j^{s_j}Z_j^{s_{j-1}+s_{j+1}}$, with binary addition in the
exponent. The required $X,Y$ factors at vertices $0,1$ impose
$s_0=s_1=1$, $s_{n-1}=1-x$ and $s_2=1-y$, where setting zero
selects $X$ and setting one selects $Y$. Choosing all remaining
exponents to be zero gives the four stabilisers for
$x,y\in\{0,1\}$:

\begin{equation}\label{eq:cycle-stabs}
T_{xy}=K_0K_1K_2^{\,1-y}K_{n-1}^{\,1-x}.
\end{equation}
Their restrictions to vertices $0,1$ give the
four $XY\times XY$ Pauli combinations, with the
corresponding signs absorbed into the trusted
strings $P_{xy}$. Eq.~\eqref{eq:stab-quantum}
therefore holds.

The trusted-only subgroup is generated by $K_3,\ldots,K_{n-2}$.
Cuts crossing an edge of the interior path satisfy condition (i)
of Lemma~\ref{lem:trusted-cut}; all other nontrivial trusted cuts
satisfy condition (ii), including for $n=5$. The local commutation
patterns are derived in Appendix~\ref{app:cycle-derivation}.

Lemma~\ref{lem:trusted-cut} gives the non-GMS bound
$\mathcal B_G\leq2\sqrt{2}$. Comparing this with
$\mathcal B_G^Q=4\eta_A\eta_B$ establishes
sufficiency, while necessity follows from
Theorem~\ref{thm:product}.
\end{proof}

For the five-cycle $C_5$, Sec.~\ref{sec:robust}
derives steering inequalities that do not require
unit trusted stabiliser expectations.

The same construction extends to connected graphs
containing two adjacent degree-two vertices $u,v$
with distinct remaining neighbours $d,c$,
respectively. Let
$I=V\setminus\{u,v,c,d\}$. If $G[I]$ is nonempty
and connected, and both $c$ and $d$ have a neighbour
in $I$, the trusted-cut argument remains valid,
including in the presence of additional edges
within the trusted subgraph
(Appendix~\ref{app:cycle-derivation}).

The triangular prism also satisfies the criterion despite having
no degree-two vertex (Appendix~\ref{app:cycle-derivation},
Table~\ref{tab:prism-cuts}). A weight-two stabiliser is therefore
not necessary for saturation.

\subsection{Sparse resources with arbitrarily many untrusted laboratories}\label{sec:triangular}
The previous constructions focus on two untrusted vertices. An explicit extension follows from a tree $\mathcal T$ on $k+1$ trusted vertices. Add one untrusted vertex $u_e$ adjacent to both endpoints of every tree edge $e=(i,j)$, keeping the original edge. The resulting graph has $2k+1$ vertices and $3k$ edges. Fig.~\ref{fig:graphs}(d,e) illustrates path and star choices.
\begin{proposition}[Triangular-tree saturation]\label{prop:triangular}
For this graph-state family, fixed $X,Y$ measurements at all $k$ untrusted sites attain Eq.~\eqref{eq:hyperbola}. The certificates in Theorem~\ref{thm:robustgeneral} require only one trusted stabiliser check.
\end{proposition}
\begin{proof}
Set the untrusted generator labels $s_{u_e}=1$. The target $X,Y$ setting string $\boldsymbol x$ requires $s_i+s_j=x_e$ over $\FF_2$ on each tree edge. Fix one root label to zero and propagate along the tree, giving a solution for every context. The check $Q=\prod_{i\in R}K_i$ has no untrusted support because each $u_e$ has two trusted neighbours. For any nonempty proper $S\subset R$, the local symplectic parity between $Q$ and the witness stabiliser is
\begin{equation}\label{eq:triangle-parity}
\delta_S(\boldsymbol x)=\sum_{e\in\partial_{\mathcal T} S}(1+x_e)\pmod2.
\end{equation}
To see this, at trusted site $i$ the check has binary labels $(1,d_i\bmod2)$, where $d_i$ is its tree degree. The witness has labels $(s_i,\sum_{j\sim i}s_j+d_i)$. Summing the local symplectic pairings over $S$ cancels internal edges and leaves $1+s_i+s_j$ per crossing edge. The cut crosses at least one tree edge, so exactly half of the contexts anticommute. Condition (ii) of Theorem~\ref{thm:robustgeneral} holds, and Theorem~\ref{thm:product} supplies necessity.
\end{proof}
The incidence matrix of a tree over $\FF_2$ has row rank $k$ (eliminate leaf columns successively). Thus $\SR_{U|R}=2^k$, so for $k\ge2$ these resources are not locally unitarily equivalent to GHZ. The construction uses one independent check and $2^{k+1}$ projected terms before grouping. It does not assert constant preparation depth for arbitrary trees.

The seven-cycle offers another explicit instance. Take
$U=\{0,1,4\}$ and $R=\{2,3,5,6\}$. For $x,y,z\in\mathbb F_2$ use
\begin{align*}
T_{xyz}&=K_0K_1K_4K_6^{1-x}K_2^{1-y}K_3^z,\\
Q&=K_3K_5=Z_2X_3X_5Z_6.
\end{align*}
The binary labels of $T_{xyz}$ at $U$ are $(1,x)$, $(1,y)$ and
$(1,z)$, corresponding to the chosen $X,Y$ contexts. On a trusted
subset $S$, its local anticommutation with $Q$ is the binary sum of
the single-site symplectic pairings. In the order $(2,3,5,6)$ those
bits are $(1+y, y, x, 1+x)$. Summing these bits over $S$ gives the
parities in Table~\ref{tab:c7-trusted-cuts}. The complementary subset
has the same parity because the two full stabilisers commute.
\begin{table}[t]
\caption{Seven inequivalent trusted cuts of $C_7$, with $U=\{0,1,4\}$.
$N_{\rm ac}$ counts the contexts for which $Q$ and $T_{xyz}$
anticommute on $S$; addition in the parity column is modulo two.}
\label{tab:c7-trusted-cuts}
\centering
\begin{tabular}{lcc}
\toprule
$S$ & Local anticommutation parity & $N_{\rm ac}/8$\\
\midrule
$\{2\}$ & $1+y$ & 4/8\\
$\{2,3\}$ & $1$ & 8/8\\
$\{2,5\}$ & $1+x+y$ & 4/8\\
$\{2,6\}$ & $x+y$ & 4/8\\
$\{2,3,5\}$ & $1+x$ & 4/8\\
$\{2,3,6\}$ & $x$ & 4/8\\
$\{2,5,6\}$ & $y$ & 4/8\\
\bottomrule
\end{tabular}
\end{table}
Table~\ref{tab:c7-trusted-cuts} shows that every trusted bipartition
satisfies condition (ii) of Theorem~\ref{thm:robustgeneral}. The fixed
measurement frame therefore attains the same exact three-device
threshold without requiring a GHZ state.

\section{Asymptotic saturation of random graph states}
\label{sec:generic}

The explicit constructions use selected graph geometries and trust allocations. To determine whether a single graph state attains the boundary for many choices of untrusted laboratories with common measurement axes, we use binary cut-rank conditions distinct from the rank-width analysis of random graphs~\cite{Lee2012}.

The asymptotic statement in Proposition~\ref{thm:random} concerns ideal graph states, not experimental noise tolerance or efficient preparation. The finite-size
union bound is uninformative for small graphs; direct tests of the
sufficient rank criterion certify every pair in five of ten sampled
graphs at $n=24$, whereas the full trusted-kernel commutation test
certifies every pair in all ten (Appendix~\ref{app:graph-census}). Moreover, even a selected 20-vertex
rank-certified graph with seven trusted checks has a sufficient local
depolarisation tolerance of only $p\simeq0.008636$ with sharp measurements
(Appendix~\ref{app:reduced-checks}). Asymptotic device-boundary saturation
therefore does not imply scalable noise-robust certification.

For an untrusted subset $U$, let $R=V\setminus U$, $m=n-k$, $L=\Gamma_{U,R}$ and $W=\ker_{\FF_2}L$. The vectors in $W$ label trusted-only stabilisers. The local commutation pairing across a trusted cut $R=S\sqcup T$ is
\begin{equation}\label{eq:omega-local-general}
\omega_S(s,t)=s_S^{\mathsf T}\Gamma_{S,T}t_T+t_S^{\mathsf T}\Gamma_{S,T}s_T.
\end{equation}
The rank of the form before restricting to $W$ is $2\rank\Gamma_{S,T}$. Restriction to a subspace of codimension at most $k$ can reduce the rank by at most $2k$. Thus sufficiently large cut rank guarantees two locally anticommuting checks. A full-row-rank extension criterion handles the smaller cuts.

\begin{proposition}[Simultaneous random-graph saturation]\label{thm:random}
Let $G_n\sim G(n,1/2)$, and let $1\le k=k(n)=o(n)$. With probability tending to one, every size-$k$ untrusted subset $U$ of the same graph state attains the universal activation boundary with fixed $X,Y$ measurements. The statement also holds conditioned on connectedness.
\end{proposition}
The state and the local $X,Y$ axes are common to all size-$k$ subsets. The trusted checks and the witness may depend on the selected subset $U$.
\begin{proof}
Fix $U$, let $m=n-k$, $L=\Gamma_{U,R}$ and $W=\ker L$. Full row rank of $L$ solves $Ls_R=\boldsymbol x+\Gamma_{U,U}\mathbf1$ for all contexts. Restriction of the alternating form in Eq.~\eqref{eq:omega-local-general} to $W$ decreases rank by at most $2k$. Thus a trusted cut is certified by condition (i) whenever $\rank\Gamma_{S,T}\ge k+1$. Alternatively, full row rank of $\Gamma_{U\cup S,T}$ permits arbitrary Pauli labels on $S$ in the kernel and hence two anticommuting restrictions. The argument is the generalisation of the linear system in Appendix~\ref{app:generic-proof}.

For $s=|S|\le k$ use the full-row-rank condition, and for $k+1\le s\le m/2$ use the rank condition. Each cross-cut matrix has independent uniform binary entries. The probability of rank less than $a$ for an $a\times b$ matrix is at most $2^{a-b}$; the number of $k$-dimensional subspaces of $\FF_2^s$ is at most $4\,2^{k(s-k)}$, since $\prod_{j\ge1}(1-2^{-j})^{-1}<4$. A union bound gives
\begin{align}\label{eq:random-failure-general}
P_{\rm fail}\le\binom nk\Bigg[&2^{k-m}+\sum_{s=1}^{\min(k,\lfloor m/2\rfloor)}\binom ms 2^{k+2s-m}\nonumber\\
&+4\sum_{s=k+1}^{\lfloor m/2\rfloor}\binom ms 2^{-(s-k)(m-s-k)}\Bigg].
\end{align}
For $k=o(n)$, $\binom nk$ and $\sum_{s\le k}\binom ms$ are $2^{o(n)}$; the first two terms vanish exponentially. For the last sum set $s=k+h$ and use $\binom m{k+h}\le\binom mk m^h$ and $m-s-k\ge m/2-k$. The resulting geometric sum has ratio $m2^{-m/2+k}\to0$ exponentially, even after the subexponential prefactors. Therefore $P_{\rm fail}\to0$. Theorem~\ref{thm:robustgeneral} gives sufficiency and Theorem~\ref{thm:product} necessity. Conditioning on connectedness preserves the limit because random graphs are connected with probability $1-o(1)$.
\end{proof}
\begin{figure*}[!t]
\centering
\includegraphics[width=0.75\textwidth]{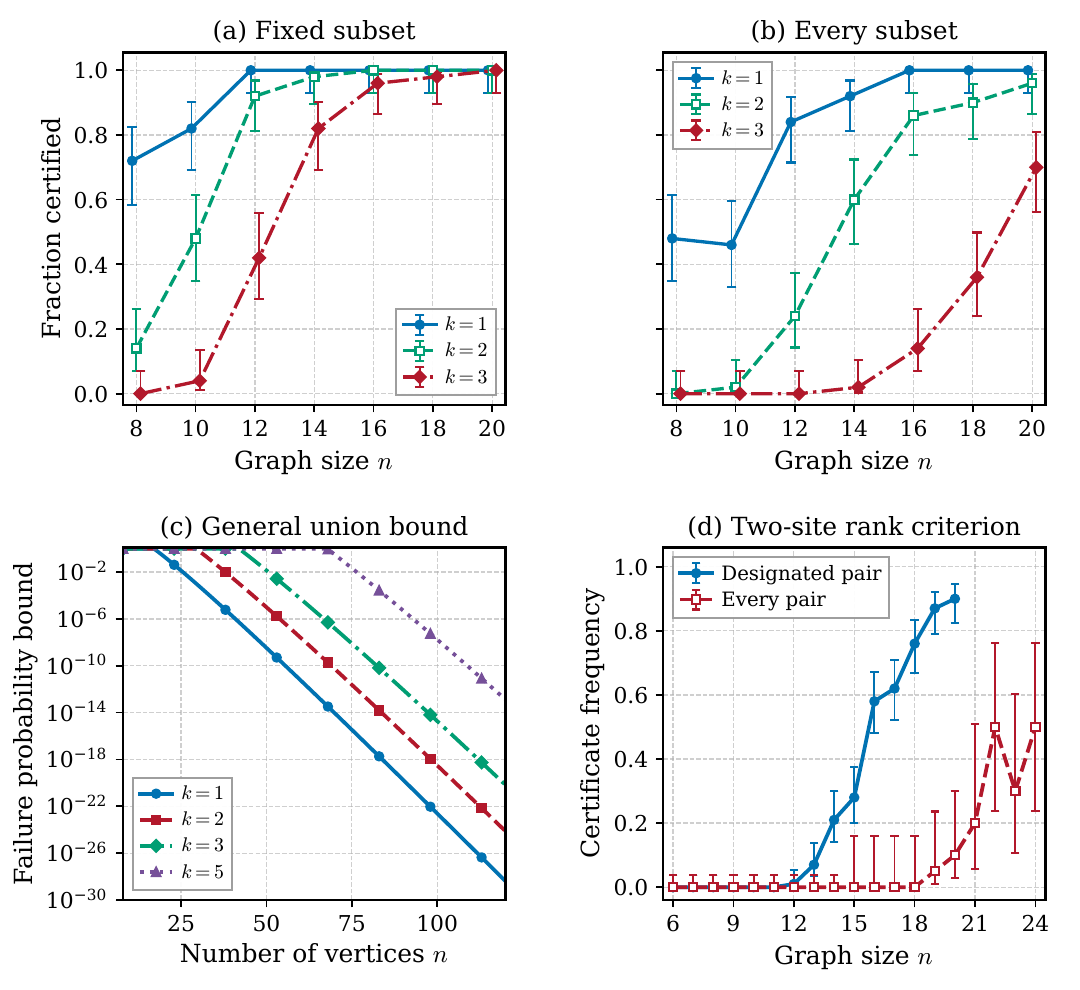}
\caption{\footnotesize Random-graph certification. (a,b) Full trusted-kernel commutation tests for fixed and all subsets of sizes $k=1,2,3$ (50 graphs per size). (c) Analytic failure bound in Eq.~\eqref{eq:random-failure-general}, clipped at one. (d) Original larger census for the sufficient two-site rank criterion of Proposition~\ref{prop:rankcriterion}: 100 samples per size through $n=14$ for all pairs, 20 at $n=15,16$ and $17$--$20$, and 10 at $n=21$--$24$; fixed pairs through $n=20$ use 100 samples per size. Error bars are 95\% Wilson intervals. The empirical tests use different sufficient criteria; failure does not exclude saturation. For $k=1$, the exact ideal-state activation frequency is the connected-graph frequency (46, 49, 50, 50, 50, 50 and 50 out of 50 at $n=8,10,\ldots,20$); the full-kernel criterion need not detect all such graphs. The analytic estimate is given in Appendix~\ref{app:generic-proof}.}\label{fig:random-general}\label{fig:random}\label{fig:randomfinite}
\end{figure*}
For $k=1$ and incompatible $X,Y$ measurements, Theorem~\ref{thm:puregme}
provides an exact control for the finite-size census: a connected graph state
is pure GME with Schmidt rank two across every single-site cut, whereas a
disconnected graph state is biseparable. Connectivity therefore determines
activation at every site of the ideal graph state. On the same 50 graph draws
at $n=8$, 46 graphs are connected, while the sufficient full-kernel criterion
certifies a designated site on 36 graphs and every single-site choice on 24.
This difference measures the conservativeness of the stabiliser criterion,
not a failure of activation. At $n=10$ the corresponding counts are 49, 41
and 23; for $n=12,14$ all 50 graphs are connected but only 42 and 46,
respectively, pass the every-site criterion. All three counts reach 50 for
$n=16,18,20$ on these draws.

With the full trusted kernel, $r=m-k=n-2k$ checks are available on the successful event. For sharp devices Eq.~\eqref{eq:general-global-noise} gives a sufficient global tolerance approaching $50\%$ as $r\to\infty$. This is not a local-noise or finite-depth guarantee.

\section{Certification under noise and finite statistics}
\label{sec:robust}

For global depolarisation, write $u=\prod_j\eta_j$, so $B_G=W_G=vu$ and $p_\Pi=v+(1-v)2^{-r}$. The penalty criterion requires $v>[c+(1-c)r]/[u+(1-c)r]$; the projected criterion requires $vu>c$. The affine criterion yields, for $u>c$,
\begin{equation}\label{eq:general-global-noise}
v>\frac{1-c+(2c-1)2^{-r}}{u-(2c-1)(1-2^{-r})}.
\end{equation}
For sharp measurements this sufficient threshold approaches $1/2$ as $r\to\infty$. The potentially exponential number of terms in the projector is relevant to deterministic setting enumeration, but not necessarily to randomised estimation.

\subsection{Projected witness for the five-cycle}

Consider $C_5$ with untrusted vertices $A=0$, $B=1$
and trusted vertices $R=\{2,3,4\}$. Let
$Q=K_3=Z_2X_3Z_4$ and take the witness stabilisers
$T_{xy}$ from Eq.~\eqref{eq:cycle-stabs}, with
$A_0=B_0=X$ and $A_1=B_1=Y$. Define
$\Pi_+=(I_R+Q)/2$ and
\begin{align}\label{eq:robust-score}
\mathcal W_{C_5}(\sigma)
&=\frac12\sum_{xyab}ab\,
\Tr[(P_{xy}+P_{xy}Q)\sigma^R_{ab|xy}]\\
&=\sum_{xyab}ab\,
\Tr[P_{xy}\Pi_+\sigma^R_{ab|xy}].\nonumber
\end{align}
This score involves eight Pauli-product correlators,
listed in Table~\ref{tab:robust-paulis}, without a
constraint on the trusted marginal. Since
$[P_{xy},Q]=0$, each $P_{xy}\Pi_+$ is Hermitian.

\begin{table}[t]
\caption{The eight signed Pauli strings forming
$2\mathcal W_{C_5}$, with their Pauli weights
$(w,w_Q)$.}
\label{tab:robust-paulis}
\begin{ruledtabular}
\begin{tabular}{cccc}
$xy$ & $T_{xy}$ & $T_{xy}Q$ & $(w,w_Q)$\\
\hline
$00$ & $+XXYIY$ & $-XXXXX$ & $(4,5)$\\
$01$ & $-XYZZY$ & $+XYIYX$ & $(5,4)$\\
$10$ & $-YXYZZ$ & $+YXXYI$ & $(5,4)$\\
$11$ & $+YYZIZ$ & $+YYIXI$ & $(4,3)$
\end{tabular}
\end{ruledtabular}
\end{table}

\begin{corollary}[Unconditional eight-correlator certificate]
\label{cor:c5robust}
Every biseparable realisation with two untrusted
and three individually trusted parties satisfies
\begin{equation}\label{eq:c5-robust-safe}
\mathcal W_{C_5}\leq2\sqrt2.
\end{equation}
For the ideal five-cycle with the fixed unsharp
Pauli measurements,
\begin{equation}\label{eq:c5-robust-ideal}
\mathcal W_{C_5}(|C_5\rangle)=4\eta_A\eta_B.
\end{equation}
The witness therefore attains the universal
activation boundary without an ideal marginal
assumption. Its non-GMS bound is tight.
\end{corollary}

\begin{proof}
Exactly two contexts anticommute locally with $Q$
across each inequivalent trusted cut
(Appendix~\ref{app:robust}). Theorem~\ref{thm:robustgeneral}
therefore applies with $r=1$.

Tightness follows from Theorem~\ref{thm:robustgeneral};
an explicit saturating strategy is given in
Appendix~\ref{app:c5-saturation}.
\end{proof}

\paragraph*{Noise thresholds:}

For global white noise,
\begin{equation*}
\rho_v=v|C_5\rangle\langle C_5|+(1-v)I_{32}/32,
\end{equation*}
the projected score is
$\mathcal W_{C_5}=4v\eta_A\eta_B$. GMS is certified
whenever $v\eta_A\eta_B>1/\sqrt2$, corresponding
to a white-noise tolerance of approximately
$29.29\%$ for sharp measurements.

For independent single-qubit depolarising channels
with Heisenberg action $P\mapsto(1-p)P$ on each
nonidentity Pauli operator, the strings in
Table~\ref{tab:robust-paulis} have weights $3$, $4$
and $5$, with multiplicities $1$, $4$ and $3$,
respectively (Appendix~\ref{app:robust}). Hence,
\begin{equation}\label{eq:c5-local-depol}
\begin{split}
\mathcal W_{C_5}(p)
=\frac{\eta_A\eta_B}{2}\big[
&(1-p)^3+4(1-p)^4\\
&+3(1-p)^5\big].
\end{split}
\end{equation}
For sharp measurements, Eq.~\eqref{eq:c5-robust-safe}
is violated for $p<0.0786302643\ldots$, corresponding
to approximately $7.86\%$ local depolarisation.
These are sufficient detection thresholds for the
specified noise models.

The projected witness requires neither marginal
reconstruction nor calibration of the untrusted
devices. The parameters $v,\eta_A,\eta_B$ describe
the intended realisation and cannot be determined
separately from the score $4v\eta_A\eta_B$.
The detection regions are shown in
Fig.~\ref{fig:noise}.

\subsection{Exact finite-visibility transition and calibration robustness}
\label{sec:visibility}

The projected bound can be strengthened by retaining
the population of the positive trusted stabiliser
sector,
\begin{equation*}
p_+=\Tr(\Pi_+\rho_R)=\frac{1+\langle Q\rangle}{2}.
\end{equation*}
The proof of Theorem~\ref{thm:robustgeneral} gives
$\mathcal W_{C_5}\leq2\sqrt2 p_+$ for cuts leaving
$R$ intact and
$\mathcal W_{C_5}\leq\min(4p_+,2)$ for cuts splitting
$R$. The affine function
$2+(2\sqrt2-2)(2p_+-1)$ majorises both bounds on
$[0,1]$. Setting $\lambda_*=2\sqrt2-2$ gives
\begin{equation}\label{eq:visibility-witness}
\mathcal V_{C_5}
:=\mathcal W_{C_5}-\lambda_*\langle Q\rangle
\leq2.
\end{equation}
By convexity, this inequality holds for every
biseparable realisation. It requires nine
correlators but only seven product settings,
since $Q$ is obtained from the trusted outcomes
of the existing $YYZXZ$ setting.

For the ideal graph state,
$\mathcal V_{C_5}=4u-\lambda_*$, where
$u=\eta_A\eta_B$, retaining the universal device
threshold. Under global white noise, the score
becomes $v(4u-\lambda_*)$.

\begin{proposition}[Exact joint visibility and sharpness boundary for the five-cycle]
\label{thm:visibility}
Let $\rho_v=v\proj{C_5}+(1-v)I/32$ with $0\leq v\leq1$, and let adjacent
untrusted vertices $0,1$ measure unbiased $X,Y$ pairs with respective
sharpnesses $\eta_A,\eta_B\in[0,1]$. Write $u=\eta_A\eta_B$ and
$c=1/\sqrt2$. The assemblage on the three individually trusted qubits
exhibits GMS if and only if
\begin{equation}\label{eq:visibility-critical}
v(4u-\lambda_*)>2,\qquad \lambda_*=2\sqrt2-2.
\end{equation}
For $u\leq c$, no visibility permits GMS. For $u>c$, the exact critical
visibility is
\begin{equation}\label{eq:joint-critical-visibility}
v_c(u)=\frac{1}{1+2(u-c)},
\qquad v_*=v_c(1)=\frac{1}{3-\sqrt2},
\end{equation}
and the assemblage admits a biseparable realisation at equality.
\end{proposition}

\begin{proof}
Eq.~\eqref{eq:visibility-witness} gives sufficiency directly, since its
score on $\rho_v$ is $v(4u-\lambda_*)$. To establish necessity, first
consider $u\leq c$, for which Theorem~\ref{thm:product} already gives a
biseparable realisation at every visibility.

For $c<u\leq1$, denote the complete assemblage by
$\Sigma_v(\eta_A,\eta_B)$. At $(v,\eta_A,\eta_B)=(v_*,1,1)$,
Appendix~\ref{app:visibility} constructs a six-component biseparable
realisation matching all accessible Pauli moments. At $(1,c,1)$, the
assemblage is non-GMS because Alice's pair is jointly measurable. Let
$\omega=\Sigma_0(1,1)$ denote the white-noise assemblage. When Bob's
measurements are sharp, linearity of the conditional states gives
\begin{equation*}
\Sigma_v(u,1)=\omega+vD+vuE,
\end{equation*}
where $D,E$ are fixed arrays of trusted operators. In the $(v,vu)$ plane,
the boundary $v=v_c(u)$ is the line segment joining $(1,c)$ and
$(v_*,v_*)$. Indeed, for $t=(v_c(u)-v_*)/(1-v_*)\in[0,1]$, one has
$v_c(u)u=tc+(1-t)v_*$. It follows that
\begin{align}\label{eq:single-noisy-interpolation}
\Sigma_{v_c(u)}(u,1)={}&t\Sigma_1(c,1)\nonumber\\
&+(1-t)\Sigma_{v_*}(1,1).
\end{align}
This equality holds for every conditional operator. Interchanging the
untrusted sites gives the corresponding interpolation for
$\Sigma_{v_c(u)}(1,u)$.

Finally, Eq.~\eqref{eq:noise-concentration} represents the joint effects
with sharpnesses $(\eta_A,\eta_B)$ as a convex mixture of outcome-relabeled
joint effects with sharpnesses $(u,1)$ or $(1,u)$. The mixture is independent
of the state, settings and outcomes, and hence induces the same identity
for complete assemblages. Each contribution on the boundary has a
biseparable realisation by Eq.~\eqref{eq:single-noisy-interpolation} or its
site-interchanged version. Outcome relabelling and convex mixing preserve
biseparability. At fixed sharpnesses, mixing with $\omega$ covers
$0\leq v<v_c(u)$. This proves necessity throughout the global-white-noise
family, including the boundary itself.
\end{proof}

\paragraph*{Origin of the exact transition:}

\begin{figure*}[!t]
\centering
\includegraphics[width=0.75\textwidth]{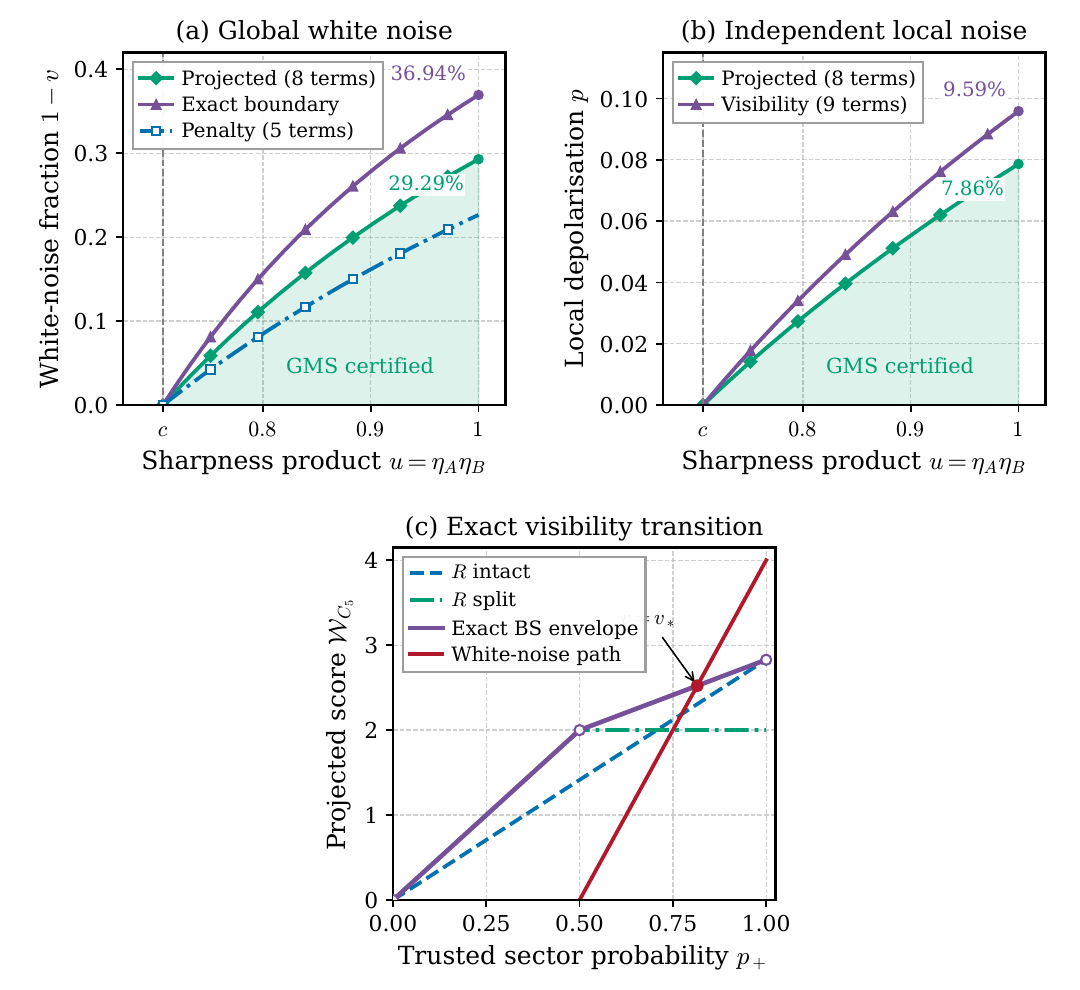}
\caption{\footnotesize Five-cycle GMS certification using the
visibility, projected and penalty witnesses
[Eqs.~\eqref{eq:visibility-witness},
\eqref{eq:robust-score} and~\eqref{eq:penalty}],
with $u=\eta_A\eta_B$.
(a) Under global white noise, the projected witness
requires $vu>1/\sqrt2$, whereas the visibility
witness requires $v(4u-\lambda_*)>2$, with
$\lambda_*=2\sqrt2-2$.
(b) Under independent local depolarisation, the
visibility score is obtained by subtracting
$\lambda_*(1-p)^3$ from Eq.~\eqref{eq:c5-local-depol}.
The shaded regions indicate certification by the
projected witness. The visibility witness tolerates
$36.94\%$ global white noise and $9.59\%$ local
depolarisation for sharp measurements.
The blue dash-dotted curve in (a) represents the
five-correlator penalty witness.
The purple global white-noise curve is the exact assemblage boundary
for every $u>c$ (Proposition~\ref{thm:visibility}); the other witness
curves give sufficient detection conditions.
(c) The exact biseparable upper envelope in Eq.~\eqref{eq:five-cycle-envelope}
joins $(0,0)$, $(1/2,2)$ and $(1,2\sqrt2)$.
The sharp-measurement white-noise trajectory
intersects the bound at $v=v_*$.}
\label{fig:noise}
\end{figure*}

The bounds for the two classes of bipartitions differ because
local stabiliser-sector coherences constrain cuts splitting $R$.
The affine bound in Eq.~\eqref{eq:visibility-witness}
joins the attainable points $(1/2,2)$ and
$(1,2\sqrt2)$, corresponding to locally dephased
and compatible-device strategies, respectively.
The universal bound $|\mathcal W_{C_5}|\leq4p_+$ additionally
constrains small sector populations. The point $(0,0)$ is attained by a
product strategy with trusted state $\ket{0}_2\ket{-}_3\ket{0}_4$ in the
negative sector. Mixing these three attainable points proves that the exact
upper envelope of biseparable projected scores at fixed $p_+$ is
\begin{equation}\label{eq:five-cycle-envelope}
\mathcal W^{\mathrm{BS}}_{\max}(p_+)=
\begin{cases}
4p_+,&0\leq p_+\leq1/2,\\
2+\lambda_*(2p_+-1),&1/2\leq p_+\leq1.
\end{cases}
\end{equation}
For arbitrary $u$, global depolarisation gives $p_+=(1+v)/2$ and
$\mathcal W_{C_5}=4vu$. For sharp measurements this reduces to $4v$.
This trajectory intersects the affine bound at
$v_*$ [Fig.~\ref{fig:noise}(c)]. The matching
biseparable realisation establishes optimality
for the full assemblage, rather than only for
the chosen witness. No additional setting or postselection is required.

For $u>c$, the exact white-noise tolerance is $1-v_c(u)$; at unit sharpness
it reaches $1-v_*\simeq36.94\%$, compared with $29.29\%$ for our projected
witness in Corollary~\ref{cor:c5robust} using the same seven settings.
For example, the critical visibility is approximately $0.82933$ for $\eta_A=\eta_B=0.9$, and $0.84332$ for $\eta_A=0.8$, $\eta_B=1$. The two local sharpnesses enter the exact boundary only through their product, even though the single-party moments may differ. This is not an optimisation over untrusted pairs or measurement frames.
For comparison, Proposition~6 in Sec.~IV.C of
Ref.~\cite{GuhneJungnitsch2011GraphDiagonal} establishes that the
same globally depolarised five-qubit ring state (denoted $R_5$ there)
is GME if and only if $v>7/19$. In that reference, the witness
of Eq.~(24) has expectation $(7-19v)/4$ on $\rho_v$, and
Eqs.~(25)--(27) provide a biseparable decomposition at $v=7/19$.
Thus,
\begin{equation}\label{eq:gme-gms-gap}
\frac{7}{19}<v\leq
\begin{cases}
v_c(u),&u>c,\\
1,&u\leq c.
\end{cases}
\end{equation}
defines an interval in which the state is genuinely multipartite
entangled but its fixed assemblage admits a biseparable realisation.
For sharp measurements its width is $v_*-7/19\simeq0.2622$;
measurement unsharpness increases this width. The interval quantifies the separation between the
state's intrinsic entanglement threshold and the operational threshold
for certification in this partially trusted experiment. No linear or
nonlinear criterion using only that assemblage can certify GME inside
this interval against arbitrary biseparable quantum realisations.
This statement does not assert that the state is non-GMS for every
possible measurement frame or allocation of trust.
For independent local
depolarisation, the visibility score is
\begin{equation*}
\mathcal V_{C_5}(p)
=\mathcal W_{C_5}(p)-\lambda_*(1-p)^3,
\end{equation*}
since $Q$ has Pauli weight three. For $u=1$,
GMS is certified for $p<0.0958663\ldots$.
Unlike Proposition~\ref{thm:visibility}, the
local-depolarisation thresholds and those in
Appendix~\ref{sec:gateerrors} are sufficient
detection conditions.

\paragraph*{Trusted measurement calibration:}

Let the implemented trusted observables be
Hermitian contractions $\widetilde P_{i,s}$
satisfying
\begin{equation*}
\|\widetilde P_{i,s}-P_{i,s}\|_\infty
\leq\varepsilon
\end{equation*}
for each nonidentity setting. A telescoping
product difference bounds the error of each
correlator by the sum of the norm errors of
its trusted factors. The eight strings in
Table~\ref{tab:robust-paulis} contain 18
nonidentity trusted factors in total, giving
$|\widetilde{\mathcal W}-\mathcal W|
\leq9\varepsilon$.

Including $Q$ gives
$|\widetilde{\mathcal V}-\mathcal V|
\leq C_\varepsilon\varepsilon$, where
$C_\varepsilon=9+3\lambda_*=3+6\sqrt2$.
The corresponding non-GMS bounds are
\begin{align}\label{eq:calibrated}
\widetilde{\mathcal W}_{C_5}
&\leq2\sqrt2+9\varepsilon,\\
\widetilde{\mathcal V}_{C_5}
&\leq2+C_\varepsilon\varepsilon.\nonumber
\end{align}
Accounting for both the score reduction and
the bound shift, a sufficient predicted
white-noise detection condition is
\begin{equation*}
v(4u-\lambda_*)>2+2C_\varepsilon\varepsilon.
\end{equation*}
The observed score need only exceed the
corresponding bound in Eq.~\eqref{eq:calibrated}.

For a Pauli-axis rotation through an angle
$\theta$, $\varepsilon=2\sin(|\theta|/2)$;
for unbiased attenuation by a factor $\kappa$,
$\varepsilon=1-\kappa$. A common unitary rotation
of the entire Pauli frame at each trusted site
preserves the biseparable bound by local-unitary
invariance, although it may change the score
for a fixed state. Independent setting
errors need not preserve this bound.

\subsection{Comparison with graph-state steering criteria}

Li \emph{et al.}~\cite{Li2015} derive high-order steering
criteria from complementary local bases and graph-colouring
probability scores. Sarkar \emph{et al.}~\cite{Sarkar2026}
use a sum of graph generators with two settings per site
and one characterised laboratory for state certification.
Both approaches differ from Definition~\ref{def:gms}
in their trust or hidden-model assumptions.

For comparison under the same trust allocation, we adapt
the generator sum to $C_5$, with untrusted $X,Z$ measurements
at vertices $0,1$ and characterised Pauli measurements at
the remaining vertices. Its ideal-state score is
$2u+\eta_A+\eta_B+1$, where $u=\eta_A\eta_B$, and is
multiplied by $v$ under global white noise.

\begin{proposition}[Exact adapted generator bound]
\label{prop:gen-exact}
The maximum of $\sum_{j=0}^4\langle K_j\rangle$ over
biseparable quantum realisations with untrusted binary
$X,Z$ labels at vertices $0,1$ and characterised Pauli
measurements at vertices $2,3,4$ is
\begin{equation}\label{eq:generator-bracket}
B_K=2+\sqrt5.
\end{equation}
\end{proposition}

The proof and a saturating realisation are given in
Appendix~\ref{app:generator-exact}.

For sharp measurements, the adapted generator score
tolerates global white noise below
$1-(2+\sqrt5)/5\simeq15.28\%$.
The penalty score is $4v-(4-2\sqrt2)(1-v)$, giving
a noise tolerance of
$(4-2\sqrt2)/(8-2\sqrt2)\simeq22.65\%$.
Table~\ref{tab:benchmark} compares these four specified
witnesses under the same trust allocation. The adapted generator uses
$X,Z$ at the untrusted sites, whereas the three stabiliser-cut witnesses
use $X,Y$. The comparison is between particular certificates, not an
optimisation over frames or an external performance record.

\begin{table}[!htbp]
\caption{Five-cycle witness comparison under the same
trust allocation, with sharp measurements and global
white noise. Terms count nonconstant correlators;
settings count joint product configurations. All
bounds are analytical.}
\label{tab:benchmark}
\begin{ruledtabular}
\begin{tabular}{lcccc}
Score & Terms & Settings & Bound & Noise\\
\hline
Generator & 5 & 3 & $2+\sqrt5$ & $15.28\%$\\
Penalty & 5 & 4 & $2\sqrt2$ & $22.65\%$\\
Projected & 8 & 7 & $2\sqrt2$ & $29.29\%$\\
Visibility & 9 & 7 & $2$ & $36.94\%$
\end{tabular}
\end{ruledtabular}
\end{table}

Under the different trust assumptions of Ref.~\cite{Li2015},
their three-setting colour-class criterion gives a white-noise
tolerance of $16.37\%$ for $C_5$. The derivation and the
model distinction are given in Appendix~\ref{app:li-benchmark}.

The generator comparison concerns the specified linear
functional, rather than all possible certificates
obtainable from generator measurements.

\subsection{Measurement protocol}\label{sec:protocol}

\begin{figure*}[!tbp]
\centering
\includegraphics[width=.85\textwidth]{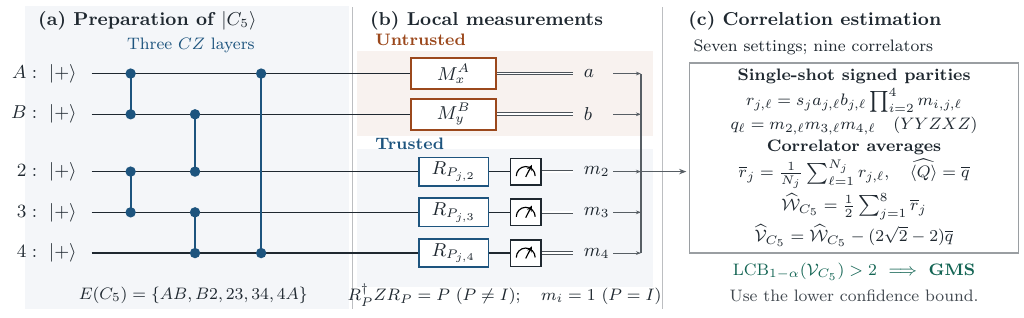}
\caption{\footnotesize Proposed five-cycle certification experiment.
(a) Prepare five $\ket+$ states and apply five controlled-$Z$
gates in three disjoint-gate layers.
(b) Distribute the local settings corresponding to
Table~\ref{tab:robust-paulis}. The untrusted devices return
binary outcomes $a,b$, while the trusted devices perform
local Pauli measurements. Independent outcome flips
simulate unsharp measurements at the untrusted sites.
(c) Estimate the signed outcome parities using
Eq.~\eqref{eq:estimator}. The $YYZXZ$ records give both
$YY$ correlators and the trusted stabiliser $Q$.
GMS is certified when the lower confidence bound in
Eq.~\eqref{eq:finite-sampling} exceeds two, or the
calibration-adjusted bound in Eq.~\eqref{eq:calibrated}.}
\label{fig:protocol}
\end{figure*}

The eight projected correlators and the additional
trusted stabiliser $Q$ can be measured using seven
joint product settings, without state or assemblage
tomography. Fig.~\ref{fig:protocol} illustrates
the protocol. The preparation and noise models determine
the predicted scores but are not assumptions of the
steering inequalities.

\textit{Preparation:}
Prepare $\ket+^{\otimes5}$ and apply controlled-$Z$
gates along the cycle edges to obtain $\ket{C_5}$.
Graph-state preparation and local correlation readout
have been demonstrated in photonic
systems~\cite{BellGraphSecret2014,GraphPhotons2007,Li2015},
although these experiments do not implement the
present GMS test.

\textit{Measurement settings:}
The untrusted devices receive settings $x,y\in\{0,1\}$
and return binary outcomes. In the intended implementation,
they measure $X$ or $Y$. Independent outcome flips with
probabilities $(1-\eta_A)/2$ and $(1-\eta_B)/2$
implement the unsharp POVMs of Eq.~\eqref{eq:pauli}.

The trusted parties measure the Pauli factors in
Table~\ref{tab:robust-paulis}. Both $YY$ correlators
and $Q$ are obtained from $YYZXZ$, omitting irrelevant
outcomes when forming the corresponding parities.
The remaining six correlators require separate settings.
Only the local setting is supplied to each device; the
untrusted devices receive no joint setting label or additional
information about the other laboratories' inputs. The shared
state and any classical registers are independent of the setting
choices, and the parties do not communicate during a run.
Thus the untrusted observables associated with $x,y$ do not
depend on the trusted settings.

\textit{Correlation estimation:}
For a score $F=f_0+\sum_j c_j\langle S_j\rangle$,
group compatible correlators into joint settings $g$.
Let $J_g$ denote the terms measured in setting $g$
and $r_{j,\ell}=\pm1$ the signed parity from run
$\ell$. Define
\begin{align}\label{eq:estimator}
Z_{g,\ell}&=\sum_{j\in J_g}c_jr_{j,\ell},
\qquad
L_g=\tfrac12(\max Z_g-\min Z_g),\nonumber\\
\widehat F&=f_0+
\sum_g\frac1{N_g}\sum_{\ell=1}^{N_g}Z_{g,\ell}.
\end{align}
Here the extrema range over attainable outcomes in setting $g$;
$L_g\leq\sum_{j\in J_g}|c_j|$. For the projected witness, $f_0=0$,
six groups have $L_g=1/2$ and the shared $YY$ group has $L_g=1$.
For the visibility witness, the signed parities $r_1,r_2$ of
$YYZIZ$ and $YYIXI$ in this shared setting satisfy $q=r_1r_2$,
where $q$ is the measured $Q$ parity. Consequently
\begin{equation*}
Z_g=(r_1+r_2)/2-\lambda_*r_1r_2.
\end{equation*}
Its attainable values are $1-\lambda_*$, $\lambda_*$ and
$-1-\lambda_*$. Since $\lambda_*>1/2$, the half-width is
$L_g=1/2+\lambda_*$, without any assumption on the state.

The parities obtained from a common measurement record
need not be independent. Applying Hoeffding's
inequality~\cite{Hoeffding1963} to independent runs gives,
with probability at least $1-\alpha$,
\begin{equation}\label{eq:finite-sampling}
F\geq\widehat F-
\sqrt{2\ln(1/\alpha)\sum_g L_g^2/N_g}.
\end{equation}
GMS is certified when this lower confidence bound exceeds
$B_F$, including the calibration correction in
Eq.~\eqref{eq:calibrated} where applicable.

The steering inequalities assume local measurements
without communication, characterised trusted devices
and no setting-dependent sample selection. The
confidence bound additionally assumes independent
trials with fixed setting counts, a randomly ordered setting
schedule hidden from the devices except for their local inputs,
and fair sampling if losses are discarded. It does not account for
drift or memory between trials.

For a fixed total count $N=\sum_gN_g$, Cauchy--Schwarz
gives the optimal continuous allocation
$N_g=NL_g/L$, where $L=\sum_gL_g$.
The generator terms group as $(K_0,K_2)$,
$(K_1,K_3)$ and $K_4$, giving $L=5$.
For the penalty witness, $Q$ and $T_{11}$ share
$YYZXZ$, while the other three terms require
separate settings. Hence,
\begin{equation*}
L=
\begin{cases}
5, & \text{generator},\\
4+\lambda, & \text{penalty},\\
4, & \text{projected},\\
7/2+\lambda_*, & \text{visibility},
\end{cases}
\end{equation*}
where $\lambda=4-2\sqrt2$.
The constant offset $f_0=-\lambda$ is included
in the penalty estimator.

For a predicted mean $F>B_F$, define the certification
margin $\Delta=F-B_F$. Combining the confidence
correction with a second Hoeffding tail controlling
the probability of missing a violation gives the
sufficient continuous shot count
\begin{equation}\label{eq:shotbudget}
N>
\frac{2L^2}{\Delta^2}
\left(
\sqrt{\ln(1/\alpha)}+\sqrt{\ln(1/\beta)}
\right)^2.
\end{equation}
This ensures confidence $1-\alpha$ and detection
probability at least $1-\beta$ under the stated
independent-trial model. We round the individual
setting counts upward, increasing the count by
one if equality occurs. At $v=0.90$ and $\alpha=\beta=0.01$, the projected
and visibility witnesses require sufficient budgets of 992 and 951 shots,
respectively. The latter uses 110 shots in each of six settings and
291 in the shared setting. Full shot
budgets and an illustrative gate/readout noise model are reported in
Appendix~\ref{sec:gateerrors}; these are sufficient worst-case estimates,
not optimal sample complexities or a demonstration of laboratory separation.

\subsection{Noise robustness of the one-check family}
\begin{figure*}[!t]
\centering\includegraphics[width=0.75\textwidth]{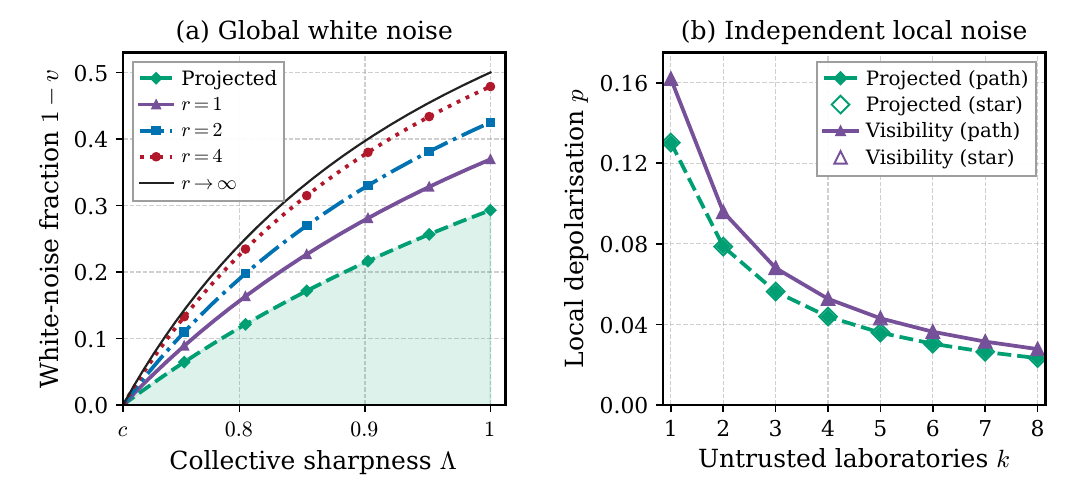}
\caption{\footnotesize Generalised noise robustness. Global white-noise tolerances are sufficient bounds for one or multiple trusted checks, with the exact five-cycle boundary established separately in Proposition~\ref{thm:visibility}. Local depolarisation thresholds are calculated from stabiliser Pauli weights for the structured family. The seven-cycle and triangular path are distinct resources.}\label{fig:collective-noise}
\end{figure*}

For one check, $p_\Pi=(1+\langle Q\rangle)/2$ and Eq.~\eqref{eq:affine-general-k} becomes $V_G=W_G-(c-1/2)\langle Q\rangle\le1/2$. Thus under global white noise,
\begin{equation}\label{eq:onecheck-global}
v>\frac{1}{2u-\sqrt2+1}
\end{equation}
is sufficient for GMS. With sharp devices it gives $36.94\%$ global noise tolerance for every triangular tree. This is a sufficient witness threshold, unlike the exact five-cycle transition. Under independent local depolarisation the predicted projected score is $u\,2^{-(k+1)}\sum_{\boldsymbol x,b}(1-p)^{\mathrm{wt}(T_{\boldsymbol x}Q^b)}$ and the check expectation is $(1-p)^{\mathrm{wt}(Q)}$. The seven-cycle has four weight-five, eight weight-six and four weight-seven terms; its sufficient projected and affine tolerances are approximately $5.63\%$ and $6.80\%$. Fig.~\ref{fig:collective-noise} contrasts global robustness with the decrease in local-noise tolerance for the structured family. The numerical thresholds are the first crossings of the corresponding witness bounds.
The decrease under local noise also follows from the Pauli support of the
correlators. Every $T_{\boldsymbol x}Q^b$ acts nontrivially at all $k$ untrusted
sites. At unit sharpness, independent local depolarisation therefore gives
$W_G\leq(1-p)^k$, while $\langle Q\rangle\geq0$. Violation of the one-check
affine inequality requires
\begin{equation}\label{eq:local-noise-necessary}
p<1-2^{-1/k}=\frac{\ln2}{k}+O(k^{-2}).
\end{equation}
This is a necessary condition for violation by this witness, not an
assemblage-level impossibility bound for GMS.

\subsection{Randomised certification at fixed statistical margin}\label{sec:randomised-protocol}
For the one-check family, let $\lambda=c-1/2$. To estimate $V_G$, in each independent round choose the projected-score branch with probability $1/(1+\lambda)$, then sample $(\boldsymbol x,b)$ uniformly with $b\in\{0,1\}$ and measure the signed parity of $T_{\boldsymbol x}Q^b$. Otherwise measure $Q$ (the untrusted outputs are ignored). Give the first parity the weight $1+\lambda$ and the second the weight $-(1+\lambda)$. Thus the estimator $Z$ has mean $V_G$ and $|Z|\le1+\lambda$. The branch, other laboratories' settings and the check label are not revealed to an untrusted site; only its own local input is supplied. In the check branch choose arbitrary local inputs independently of the source. The trusted marginal is independent of those inputs by no signalling. Fig.~\ref{fig:general-protocol} depicts the procedure.

For independent trials with fixed devices, Hoeffding's inequality~\cite{Hoeffding1963} gives the one-sided confidence correction $(1+\lambda)\sqrt{2\ln(1/\alpha)/M}$. A sufficient number of rounds to certify with false-positive probability at most $\alpha$ and miss probability at most $\beta$, for predicted margin $\Delta=V_G-1/2>0$, is
\begin{equation}\label{eq:random-shot}
M>\frac{2(1+\lambda)^2}{\Delta^2}\left(\sqrt{\ln(1/\alpha)}+\sqrt{\ln(1/\beta)}\right)^2.
\end{equation}
For $v=0.9$, $u=1$ and $\alpha=\beta=0.01$ this gives 1177 rounds. The guarantee has no explicit dependence on $2^{k+1}$ at fixed margin. It is not a claim of constant state-preparation cost, or immunity to device drift, losses or local depolarisation. Eq.~\eqref{eq:random-shot} is distinct from the fixed-setting allocation of Sec.~\ref{sec:protocol}; the protocol and shot curves are collected in Appendix~\ref{app:randomised-estimation}.

\section{Discussion and conclusions}\label{sec:discussion}

The collective obstruction arises from the statistics of independent outcome errors. Although no individual measurement pair need be jointly measurable, the joint effects can admit a mixture in which each component has one compatible laboratory. That laboratory can be separated from the remaining systems without changing any conditional operator. Adding trusted sites cannot remove this obstruction. Within the orthogonal qubit-block class, the product of sharpnesses is therefore the relevant device quantity, rather than the number of locally incompatible pairs. The block extension does not classify arbitrary qudit POVMs.

The pure-state support criterion identifies a different restriction. If the occupied trusted support contains a two-dimensional fixed-factor subspace, incompatible measurements can act within its preimage while leaving one trusted group separable from the rest. The absence of such a subspace prevents this type of hidden steering within a proper subset of laboratories. The criterion depends on support geometry, whereas noise tolerance also depends on the state within that support. In particular, universal activation at Schmidt rank two does not give a state-independent violation margin.

Graph-state constructions distinguish the existence of an activating state from the performance of a fixed resource. Triangular-tree states attain the device limit with one trusted check and have Schmidt rank $2^k$ across the untrusted-versus-trusted cut. Random graphs attain the ideal-state limit for many trust allocations, but the witnesses may depend on the chosen allocation. The number and weight of the measured Pauli strings remain relevant in a noisy experiment. The randomised estimator controls sampling error at a fixed violation margin under independent trials; it does not control state-preparation cost, local depolarisation or adversarial memory effects.

The exact five-cycle transition identifies a finite interval of globally depolarised GME states whose assemblages admit biseparable realisations for the specified adjacent $X,Y$ frames. Improving the measurement sharpness within that frame moves the certification boundary without changing the GME threshold of the state. The local-noise, calibration and statistical bounds have a different status: they determine sufficient conditions for specified tests, not exact transitions of all assemblages. This distinction is relevant when using graph states in partially trusted verification, computation and secret sharing~\cite{Raussendorf2001,BellGraphSecret2014}; no computational advantage or cryptographic security follows from the activation theorems alone.

The present results leave several questions open concerning the
interplay between state structure, measurement incompatibility,
and genuine multipartite steering. Extending the support criterion
to mixed states requires an understanding of how the geometry of
the support, together with the statistical weights and correlations
within it, governs the activation of GMS. For nonorthogonal
measurements or pairs with setting-dependent sharpness, it remains
to establish whether an exact collective activation boundary can
be obtained and how such a boundary relates to the general
measurement-decomposition criterion of Ref.~\cite{Porto2026}.
Another open problem concerns the exact robustness of graph-state
assemblages under local noise, for which matching biseparable
constructions analogous to that obtained here for the five-cycle
state under global white noise are yet to be established.
In sequential steering scenarios
\cite{Mohan2019,MukherjeePan2021,RoyBera2026,Wagner2020,RoyPan2023},
the interplay between measurement sharpness and postmeasurement
dynamics introduces further constraints on the distribution of
GMS among successive observers. Finally, the operational
implications of the activation boundaries established here
for distributed randomness certification and multipartite
cryptography
\cite{Li2024Randomness,Branciard2012,Ribeiro2018,Grasselli2021,Xiang2017}
remain to be investigated within the respective protocol-specific
frameworks.
\section{Acknowledgements}
P. R. acknowledges financial support from the S. N. Bose National Centre for Basic Sciences, Kolkata.
ChatGPT (5.6 sol, OpenAI) was used for language refinement, \LaTeX{} formatting and assistance with code and consistency checks. The author takes responsibility for the content, accuracy and scientific integrity of the manuscript.

\section{Data availability}
The code used to obtain the numerical results is available in Ref.~\cite{RoyGMSCode2026}. 

\appendix
\section{Proof of the collective activation boundary}\label{app:mermin}
\subsection{Parity coupling and exact outcome-noise concentration}
\begin{lemma}[Coupling of parity-conditioned product distributions]\label{lem:parity}
Let $S_1,\ldots,S_k\in\{\pm1\}$ be independent, with means $\eta_j\in[0,1]$. If $\Lambda=\prod_j\eta_j<1$, the conditional distributions $\mu_+,\mu_-$ given positive and negative parity admit a coupling supported on pairs $(\boldsymbol u,\boldsymbol v)$ that differ in exactly one coordinate.
\end{lemma}
\begin{proof}
For $k=1$ the claim is immediate. For $k>1$, first couple the first signs with their marginals conditioned on total parity. Given the first sign $s$ and total parity $p$, the tail distribution is its original independent distribution conditioned on parity $ps$. If the two first signs agree, the two tails have opposite parity and can be coupled by induction. If they differ, the tail distributions coincide and can be sampled identically. The construction preserves both conditional marginals, because in each branch each tail has precisely the required conditional law. Zero-probability branches are omitted. This also handles deterministic coordinates: if a tail is deterministic, branches requiring the absent parity have zero weight. For $\Lambda=1$ the original distribution is deterministic and the concentration identity is trivial.
\end{proof}
Let $\mu(\boldsymbol s)=\prod_j(1+\eta_js_j)/2$, with parity probabilities $p_\pm=(1\pm\Lambda)/2$. If $\gamma$ is the coupling from Lemma~\ref{lem:parity}, then
\begin{equation}
\mu=\sum_{\boldsymbol u,\boldsymbol v}\gamma(\boldsymbol u,\boldsymbol v)(p_+\delta_{\boldsymbol u}+p_-\delta_{\boldsymbol v}).
\end{equation}
The component associated with an edge of the cube has deterministic signs $u_j$ at $j\ne r$, and a single random sign of mean $u_r\Lambda$ at its differing coordinate $r$. Inserting this probability identity into the outcome-flip expansion of the sharp effects yields the exact identity
\begin{align}\label{eq:noise-concentration}
&\bigotimes_j\frac{I+a_j\eta_j P^{(j)}_{x_j}}2\nonumber\\
&=\sum_{\boldsymbol u,\boldsymbol v}\gamma(\boldsymbol u,\boldsymbol v)
\frac{I+a_ru_r\Lambda P^{(r)}_{x_r}}2\nonumber\\[-2pt]
&\qquad\qquad\otimes\bigotimes_{j\ne r}\frac{I+a_ju_jP^{(j)}_{x_j}}2,
\end{align}
where tensor factors are understood in their original site order. All lower-order effects and conditional states are preserved, not only the full correlators.

\subsection{Biseparable realisation and block reduction}\label{app:symmetric-decomposition}
When $\Lambda\le c$, the exceptional site has parent POVM $G_{s,t}=[I+u_r\Lambda(sP_0+tP_1)]/4$. Anticommutation gives $(sP_0+tP_1)^2=2I$, so $G_{s,t}\succeq0$, and summing over either sign reproduces the appropriate effect. Given any shared state $\rho$, define $\omega_{s,t}=\Tr_r[(\sqrt{G_{s,t}}\otimes I)\rho(\sqrt{G_{s,t}}\otimes I)]$. The state $\sum_{s,t}|s,t\rangle\langle s,t|\otimes\omega_{s,t}$ is normalised and separable across $r|\bar r$; a deterministic response $s$ or $t$ at $r$, and the original sharp relabelled measurements at the other sites, reproduce that component. Classical registers at untrusted laboratories allow the components in Eq.~\eqref{eq:noise-concentration} to be mixed without changing the trusted Hilbert spaces. This establishes a physical biseparable model for every state.
For block-diagonal measurements, the local block projectors commute with all effects; dephasing the shared state in the joint block sectors leaves the assemblage unchanged. Each sector either contains a compatible one-dimensional block or has product sharpness bounded by $\prod_j\eta_j^{\max}$. Mixing the resulting biseparable models proves the block converse. The fully DI case follows by dropping $R$ and taking the full trace.

The following purification lemma is used to construct the biseparable realisation in Appendix~\ref{app:fixed-frame}.
\begin{lemma}[Purification of an assemblage]
\label{lem:hjw}
Let $\{\tau_{b|y}\}_{b,y}$ be a finite family of
positive operators on a finite-dimensional system
$R$, satisfying $\sum_b\tau_{b|y}=\omega\neq0$
for every $y$. There exists a system $B'$ of
dimension $\rank\omega$, a possibly subnormalised
pure state on $B'R$, and a POVM family
$\{N_{b|y}\}_{b,y}$ on $B'$ that realises the
assemblage.
\end{lemma}

\begin{proof}
Since $0\preceq\tau_{b|y}\preceq\omega$, every
$\tau_{b|y}$ is supported on $\operatorname{supp}\omega$.
Write the spectral decomposition on this support as
\begin{equation*}
\omega=\sum_iw_i\ket i\!\bra i,
\qquad w_i>0,
\end{equation*}
and choose the purification
\begin{equation*}
\ket\Omega=\sum_i\sqrt{w_i}\ket i_{B'}\ket i_R.
\end{equation*}
Define
\begin{equation}\label{eq:hjw-povm}
N_{b|y}
=\left(
\omega^{-1/2}\tau_{b|y}\omega^{-1/2}
\right)^{\mathsf T},
\end{equation}
where the inverse acts on $\operatorname{supp}\omega$
and the transpose is taken in its eigenbasis.
These effects are positive and satisfy
\begin{equation*}
\sum_bN_{b|y}
=\left(\omega^{-1/2}\omega\omega^{-1/2}\right)^{\mathsf T}
=I_{B'}.
\end{equation*}
Direct substitution gives
\begin{align*}
\Tr_{B'}[(N_{b|y}\otimes I_R)\proj{\Omega}]
&=\omega^{1/2}N_{b|y}^{\mathsf T}\omega^{1/2}\\
&=\tau_{b|y}.
\end{align*}
This is the Hughston--Jozsa--Wootters (HJW)
construction~\cite{HJW1993}.
\end{proof}

\subsection{Multipartite GHZ construction}
\label{app:many-ghz}

We establish achievability in Theorem~\ref{thm:product} and Corollary~\ref{cor:fullydi}. Let $N\geq3$ denote the total number of parties
and define $C_j=D_{j,0}+iD_{j,1}$, where
$D_{j,x}$ are Hermitian binary contractions. Consider
the Mermin-type full-correlator functional
\begin{equation*}
\mathcal M_N=
\Re\left\langle\bigotimes_{j=1}^{N}C_j\right\rangle,
\end{equation*}
related to the Mermin--Ardehali--Belinskii--Klyshko (MABK)
inequalities~\cite{Mermin1990,Ardehali1992,Belinskii1993,
Uffink2002}. For the ideal GHZ state with $X,Y$ measurements
at every site, $\mathcal M_N=2^{N-1}$, since
$X+iY=2\ket{0}\bra{1}$.

To derive the biseparable bound, consider the numerical
radius $w(\bigotimes_{j=1}^{m}C_j)$. For a single party,
$w(C_j)\leq\sqrt{2}$, since the expectation value of each
binary contraction lies in $[-1,1]$. For $m\geq2$, we show
that
\begin{equation*}
w\left(\bigotimes_{j=1}^{m}C_j\right)\leq2^{m-1}.
\end{equation*}
Each pair of binary contractions can be dilated to a pair
of reflections on a common enlarged Hilbert space.
By Jordan's lemma, the two reflections admit a simultaneous
decomposition into one- and two-dimensional invariant
subspaces. In each irreducible two-dimensional block,
a suitable basis gives
\begin{equation*}
C_j=
\begin{pmatrix}
0 & z_j\\
w_j & 0
\end{pmatrix},
\qquad |z_j|^2+|w_j|^2=4.
\end{equation*}
One-dimensional blocks can be embedded into this form
by adjoining the corresponding block with opposite signs.
The tensor product decomposes into two-dimensional blocks
associated with complementary bit strings. Each block
has numerical radius
\begin{equation*}
\frac{1}{2}\left(
\left|\prod_{j=1}^{m}z'_j\right|
+\left|\prod_{j=1}^{m}w'_j\right|
\right)\leq2^{m-1},
\end{equation*}
where the primed variables account for exchanges of $z_j$
and $w_j$. The inequality follows by applying the
Cauchy--Schwarz inequality to the first two sites,
\begin{equation*}
|z'_1z'_2|+|w'_1w'_2|\leq4,
\end{equation*}
and using $|z'_j|,|w'_j|\leq2$ at the remaining sites.
Compression to the original Hilbert space cannot increase
the numerical radius.

For a product state across a bipartition containing
$r$ and $N-r$ parties, the expectation value factorises.
The numerical-radius bounds therefore give
\begin{equation*}
|\mathcal M_N|\leq
\begin{cases}
2^{N-2}, & 2\leq r\leq N-2,\\
\sqrt{2}\,2^{N-2}, & r=1\ \text{or}\ N-1.
\end{cases}
\end{equation*}
By convexity, every biseparable realisation satisfies
\begin{equation*}
\mathcal M_N\leq\sqrt{2}\,2^{N-2}.
\end{equation*}
This bound holds for arbitrary local binary contractions,
including the fixed trusted observables.
The extension to infinite-dimensional untrusted systems
follows by approximating the shared state on finite-dimensional
local subspaces and compressing the corresponding observables.

For the GHZ state with unsharp $X,Y$ measurements at the
$k$ untrusted parties and sharp $X,Y$ measurements at every
trusted party,
\begin{equation*}
\mathcal M_N^{\mathrm{GHZ}}
=2^{N-1}\prod_{j=1}^{k}\eta_j.
\end{equation*}
Embedding the GHZ state into maximising qubit blocks at the untrusted
sites replaces each $\eta_j$ by $\eta_j^{\max}$ in this score. Violation
of the biseparable bound then gives Eq.~\eqref{eq:hyperbola} for
any $N\geq3$ with $k\le N$. For $k=2$ it gives achievability in
Theorem~\ref{thm:product} whenever
$\eta_A^{\max}\eta_B^{\max}>1/\sqrt2$. The proof uses only the
binary-contraction bounds, so embeddings into larger local dimensions
and extensions of the trusted observables as Hermitian contractions
leave the non-GMS bound valid.

\subsection{A fixed-frame counterexample}\label{app:fixed-frame}

The existence of an activating state above the universal
boundary does not guarantee GMS for a fixed state and
measurement frame. Consider a three-vertex star graph state
with its two leaves untrusted. Local Hadamard transformations
at the leaves map the graph state to the three-qubit GHZ
state and the $X,Y$ measurement settings to $Z,-Y$.
Local phase rotations about the $Z$ axes, compensated
at the trusted vertex, transform these settings to $Z,X$
while preserving the GHZ state.

Let $\eta_A=\eta_B=h=27/32$ and $u=h^2$. The corresponding
trusted assemblage is
\begin{align}\label{eq:counter-assembly}
8\sigma_{ab|00}
&=(1+ab u)\id+(a+b)hZ,\\
8\sigma_{ab|01}
&=\id+ahZ,\nonumber\\
8\sigma_{ab|10}
&=\id+bhZ,\nonumber\\
8\sigma_{ab|11}
&=\id+ab uX.\nonumber
\end{align}
Although $h>2^{-1/4}$, this assemblage admits a
biseparable realisation. For $s=(s_0,s_1)\in\{\pm1\}^2$,
define the subnormalised conditional operators
\begin{align}\label{eq:counter-model}
32\tau_{b|0,s}
&=(1+bs_0u)\id+(ds_0+eb)Z,\\
32\tau_{b|1,s}
&=\id+ds_0Z+us_1bX,\nonumber
\end{align}
where $d=7/10$ and $e=79/80$. These operators are
positive semidefinite, since
\begin{align*}
d+e&=2h\leq1+u,\\
|d-e|&\leq1-u,\\
d^2+u^2&\leq1.
\end{align*}
In particular, the narrowest of the first two positivity margins is
$1-u-|d-e|=3/5120>0$, exactly.
Their marginals are independent of the measurement setting,
\begin{equation*}
\sum_b\tau_{b|0,s}
=\sum_b\tau_{b|1,s}
=\frac{1}{16}(\id+ds_0Z).
\end{equation*}
Substituting Eq.~\eqref{eq:counter-model} gives
\begin{equation}\label{eq:counter-decomp}
\sigma_{ab|xy}
=\sum_{s:s_x=a}\tau_{b|y,s}
+\sum_{s:s_y=b}\tau_{a|x,s}.
\end{equation}
Each term contributes a total statistical weight of $1/2$.
Lemma~\ref{lem:hjw} in Appendix~\ref{app:symmetric-decomposition}
gives quantum realisations of these terms, separable across
$A|BC$ and $B|AC$, respectively. Thus, the assemblage
is non-GMS despite satisfying
\begin{equation*}
\eta_A\eta_B=\frac{729}{1024}>\frac{1}{\sqrt{2}}.
\end{equation*}
Since local outcome randomisation preserves the non-GMS
property, this configuration also fails to demonstrate
GMS for all equal sharpnesses $h\leq27/32$. Its activation
threshold along the equal-sharpness line therefore lies
strictly above the universal value $2^{-1/4}$.

The same measurement frame demonstrates GMS for sharp
measurements ($h=1$). The trusted conditional marginals
for a $Z$ measurement at either untrusted site are
\begin{align*}
\sum_b\sigma_{ab|0y}&=\frac{1}{4}(\id+aZ),\\
\sum_a\sigma_{ab|x0}&=\frac{1}{4}(\id+bZ).
\end{align*}
Both have rank one. Consider the $A|BC$ sector of
Eq.~\eqref{eq:tripartite-nongms}. Positivity confines
each hidden trusted marginal
$\rho_\lambda=\sum_b\tau^C_{b|y,\lambda}$ with
$p_\lambda>0$ to the $Z$ eigenspace of an outcome
$a$ for which $d_\lambda(a|0)>0$. Since the conditional
operators are positive semidefinite and sum to
$\rho_\lambda$, all $\tau^C_{b|y,\lambda}$ must be
diagonal in the $Z$ basis.

The same argument applies to the $B|AC$ sector using
the marginal $\sum_a\sigma_{ab|x0}=(\id+bZ)/4$.
In this case, each hidden trusted marginal
$\rho_\mu=\sum_a\tau^C_{a|x,\mu}$ with $q_\mu>0$
is confined to the $Z$ eigenspace of an outcome $b$
for which $d_\mu(b|0)>0$. Hence, all corresponding
conditional operators are diagonal in the $Z$ basis.

For the $AB|C$ sector, each hidden trusted state
$\rho^C_\nu$ with $r_\nu>0$ is likewise confined to
a $Z$ eigenspace, since at least one outcome of the
$Z$ measurement occurs with nonzero probability.
Every biseparable realisation must therefore produce
assemblage elements diagonal in the $Z$ basis.
However, Eq.~\eqref{eq:counter-assembly} gives
\begin{equation*}
\sigma_{ab|11}=\frac{1}{8}(\id+abX),
\end{equation*}
which contains nonzero off-diagonal elements. This
contradiction establishes GMS at $h=1$.

The higher activation threshold arises from the chosen
measurement axes rather than a lack of entanglement
in the shared state. Choosing measurement axes in the
equatorial plane of the locally equivalent GHZ state
restores saturation of the universal boundary.

\section{Proof of the leaf-graph bound}
\label{app:leafbound}

We establish Eq.~\eqref{eq:leafbound} across every
bipartition. Consider first $A|BR$, with deterministic
responses $a_x$ at $A$. For a fixed setting $y$ at
$B$, the corresponding contribution to
Eq.~\eqref{eq:projectorF} is bounded by
\begin{equation*}
\max_b\left\|
\Pi_{a_0b|0y}+\Pi_{a_1b|1y}
\right\|_\infty.
\end{equation*}
The two projectors belong to different logical
bases in Eq.~\eqref{eq:logical}, whose states have
overlap modulus $1/\sqrt2$. The norm of their
sum is therefore $1+1/\sqrt2$. Summing over $y$
gives $\F\leq2+\sqrt2$. The cut $B|AR$ is
treated analogously.

Across $AB|R$, allow the untrusted parties to
choose an outcome pair independently for each
input context. This relaxation gives an upper
bound on the score. Two contexts select projectors
from the $q$ basis and two from the $r$ basis.
Their sum is
\begin{equation*}
2\id_{\Lc}+\alpha X_{\Lc}+\beta Y_{\Lc},
\end{equation*}
where $\Lc=\operatorname{span}\{\ket u,\ket v\}$,
$X_{\Lc},Y_{\Lc}$ are the logical Pauli operators,
and $|\alpha|,|\beta|\leq1$. Its norm is
\begin{equation*}
2+\sqrt{\alpha^2+\beta^2}\leq2+\sqrt2.
\end{equation*}

Consider now a bipartition
$(S\cup U_S)|(T\cup U_T)$ with $S,T\neq\varnothing$
and $U_S\sqcup U_T=\{A,B\}$. Local measurements
at $A$ and $B$ preserve separability across $S|T$
of the conditional trusted operators. We show that
at least one logical basis in Eq.~\eqref{eq:logical}
consists of entangled states across this cut.

Suppose first that $\ket u=\ket H$ is product
across $S|T$. By Eq.~\eqref{eq:cut-rank}, there
are no edges of $H$ between $S$ and $T$.
Connectedness of $G$, together with the leaf
structure, implies $N\cap S,N\cap T\neq\varnothing$.
Writing
\begin{equation*}
\ket u=\ket{u_S}\ket{u_T},
\qquad
\ket v=\ket{v_S}\ket{v_T},
\end{equation*}
we have
\begin{align*}
\ket{u_S}&=\ket{H[S]},&
\ket{v_S}&=Z_{N\cap S}\ket{u_S},\\
\ket{u_T}&=\ket{H[T]},&
\ket{v_T}&=Z_{N\cap T}\ket{u_T}.
\end{align*}
A nonidentity $Z$ string has zero expectation
on a graph state, since it anticommutes with
a graph generator at a vertex in its support.
Consequently,
\begin{equation*}
\braket{u_S}{v_S}=\braket{u_T}{v_T}=0.
\end{equation*}
All four logical states are therefore maximally
entangled on the corresponding two-dimensional
local subspaces.

Suppose instead that $\ket u$ is entangled across
$S|T$. Let $U$ and $V$ be the bipartite coefficient
matrices of $\ket u$ and $\ket v$. If all four
states $\ket u+z\ket v$, with
$z\in\{1,-1,i,-i\}$, were product, every
$2\times2$ minor of $U+zV$ would vanish at these
four values. Each minor is a polynomial of degree
at most two in $z$ and would therefore vanish
identically. In particular, all minors of $U$
would vanish, contradicting the entanglement of
$\ket u$.

At least one logical state is thus entangled.
For $j\in N_G(p)\cap R$, the graph generator
\begin{equation*}
\widetilde K_j=X_j\prod_{k\in N_H(j)}Z_k
\end{equation*}
stabilises $\ket u$ and anticommutes with $Z_N$.
It therefore satisfies
\begin{equation*}
\widetilde K_j\ket u=\ket u,
\qquad
\widetilde K_j\ket v=-\ket v.
\end{equation*}
As $\widetilde K_j$ factors across $S|T$, the
two states within each logical basis have identical
Schmidt spectra. Hence, either both $q$ states or
both $r$ states are entangled across the cut.

The four logical states are stabiliser states:
\begin{align*}
\ket{q_\pm}
&=\frac{I\pm Z_N}{\sqrt2}\ket H,\\
\ket{r_\pm}
&=\exp(\pm i\pi Z_N/4)\ket H.
\end{align*}
They are obtained from $\ket H$ by a Pauli
measurement and a Clifford rotation, respectively.
The nonzero Schmidt coefficients of a pure
stabiliser state are equal~\cite{Hein2004}.
An entangled logical state therefore has squared
overlap at most $1/2$ with any product state across
$S|T$. By convexity, this bound also applies to
normalised separable states.

At least two of the four input contexts select
projectors onto entangled logical states, and hence
contribute at most $1/2$ each. The remaining two
contribute at most one each, giving
\begin{equation*}
\F\leq2\times\frac12+2=3<2+\sqrt2.
\end{equation*}
Combining the bounds across all bipartitions and
using convexity proves Eq.~\eqref{eq:leafbound}.

\section{Cycle, degree-two, and triangular-prism constructions}
\label{app:cycle-derivation}

For $C_n$, the stabilisers in Eq.~\eqref{eq:cycle-stabs}
have the required $XY\times XY$ signatures at vertices
$0,1$. The trusted-only subgroup $\mathcal K_R$ is
generated by $K_3,\ldots,K_{n-2}$. Let
$I=\{3,\ldots,n-2\}$ denote the interior of the
trusted path.

If a trusted cut splits $I$, an edge between two
interior vertices crosses the cut. The graph
generators at its endpoints anticommute on each
side, establishing condition (i) of
Lemma~\ref{lem:trusted-cut}.

Otherwise, $I$ lies entirely on one side. The
opposite side contains vertex $2$, vertex $n-1$,
or both. The adjacent interior generator has a
$Z$ factor on the corresponding boundary vertex.
The witness strings have an $X$ or $Y$ factor at
vertex $2$ precisely when $y=0$, and at vertex
$n-1$ precisely when $x=0$. Thus, a boundary
generator locally anticommutes with at least one
witness string. All trusted-only stabiliser
restrictions commute on this cut, establishing
condition (ii). For $n=5$, the single interior
generator $K_3$ acts on both boundary vertices,
and the same argument applies. Lemma~\ref{lem:trusted-cut}
therefore establishes saturation for every $n\geq5$.

More generally, let $u,v$ be adjacent degree-two
vertices with distinct remaining neighbours $d,c$,
respectively. Suppose that
$I=V\setminus\{u,v,c,d\}$ induces a nonempty
connected graph and that both $c$ and $d$ have
a neighbour in $I$. Choose
\begin{equation*}
T_{xy}=K_uK_vK_c^{1-y}K_d^{1-x}.
\end{equation*}
Their restrictions at $u,v$ give the required
$XY\times XY$ signatures. The trusted-only
subgroup is generated by the graph generators
associated with vertices in $I$.

A trusted cut splitting $I$ satisfies condition (i),
since it crosses an edge of the connected induced
graph $G[I]$. If $I$ lies entirely on one side,
the other side contains a nonempty subset of
$\{c,d\}$. An interior generator adjacent to
one of these vertices has a locally anticommuting
restriction with at least one witness string.
Condition (ii) follows. Additional edges within
the trusted subgraph do not change these arguments.

For the triangular prism, label the two triangles
$012$ and $345$, with edges $03,14,25$ joining
them. With vertices $0,1$ untrusted and $X,Y$
measurements, the signed witness stabilisers and
trusted-only generators are
\begin{align}\label{eq:prism-stabs}
T_{00}&=-XXXZZZ,&T_{01}&=-XYIYIZ,\\
T_{10}&=-YXXYII,&T_{11}&=+YYIZZI,\\
Q_1&=IIXYYZ,&Q_2&=IIZZZX.\nonumber
\end{align}
Their product $Q=Q_1Q_2=-IIYXXY$ is itself a stabiliser.
Table~\ref{tab:prism-cuts} lists the contexts whose trusted strings
anticommute locally with $Q$ on each inequivalent cut. At least two
contexts are suppressed on every cut.

\begin{table}[h]
\caption{Single-check certificates for the triangular prism. The listed
contexts anticommute locally with $Q=Q_1Q_2$ on $S$.}
\label{tab:prism-cuts}
\begin{ruledtabular}
\begin{tabular}{ll}
$S\subset\{2,3,4,5\}$ & Anticommuting contexts\\
\hline
$\{2\}$ & $00,10$\\
$\{2,3\}$ & $01,11$\\
$\{2,4\}$ & $10,11$\\
$\{2,3,4\}$ & $00,01$\\
$\{2,5\}$ & $01,10$\\
$\{2,3,5\}$ & $00,11$\\
$\{2,4,5\}$ & $00,01,10,11$
\end{tabular}
\end{ruledtabular}
\end{table}

Thus $Q$ satisfies case (ii) of Theorem~\ref{thm:robustgeneral}
on every trusted cut, yielding saturation with one trusted check.

\section{Cut-rank proof and random-graph estimate}
\label{app:generic-proof}

Let $a,b$ be the untrusted vertices,
$R=V\setminus\{a,b\}$, and $\Gamma$ the adjacency
matrix over $\mathbb F_2$. Define
\begin{equation}\label{eq:rank-L}
L=\Gamma_{\{a,b\},R},
\qquad
W=\ker_{\mathbb F_2}L.
\end{equation}
Vectors in $W$ label graph stabilisers supported
entirely on $R$. For a trusted bipartition
$R=S\dot\cup T$, the local symplectic pairing
of two such stabilisers is
\begin{equation}\label{eq:omega-local}
\begin{split}
\omega_S(s,t)
={}&s_S^{\mathsf T}\Gamma_{S,T}t_T\\
&+t_S^{\mathsf T}\Gamma_{S,T}s_T,
\qquad s,t\in W.
\end{split}
\end{equation}
Since $W$ has codimension at most two in
$\mathbb F_2^R$, restricting an alternating
form to $W$ decreases its rank by at most four.
Hence,
\begin{equation}\label{eq:rank-omega}
\operatorname{rank}(\omega_S|_W)
\geq2\operatorname{rank}(\Gamma_{S,T})-4.
\end{equation}
Thus, $\operatorname{rank}\Gamma_{S,T}\geq3$
guarantees locally anticommuting trusted-only
stabilisers, excluding product contributions
across this cut with the ideal trusted marginal.

\begin{proposition}[Binary cut-rank sufficient condition]
\label{prop:rankcriterion}
Suppose $\operatorname{rank}L=2$. If every nontrivial
trusted cut $S|T$ satisfies at least one of
\begin{align}\label{eq:cutrank-conditions}
&\operatorname{rank}\Gamma_{S,T}\geq3,\\
&\operatorname{rank}\Gamma_{\{a,b\}\cup S,T}
=|S|+2,\nonumber\\
&\operatorname{rank}\Gamma_{\{a,b\}\cup T,S}
=|T|+2,\nonumber
\end{align}
then $|G\rangle$ attains the universal activation
boundary with the $X,Y$ measurement pair at each
designated untrusted vertex.
\end{proposition}

\begin{proof}
The rank and extension arguments of Sec.~\ref{sec:generic} specialise to $k=2$. Full row rank of $L$ gives all four $X,Y$ contexts, and each cut in Eq.~\eqref{eq:cutrank-conditions} has a locally anticommuting pair of trusted checks. Theorem~\ref{thm:robustgeneral} then certifies activation at the universal threshold. The explicit extension equations and probability estimate below are retained to reproduce the specialised census.
\end{proof}

Proposition~\ref{prop:rankcriterion} is sufficient
but not necessary. For example, cycle graphs
may fail its rank conditions while attaining
the boundary by Corollary~\ref{cor:allcycles}.

For the specialised $k=2$ census, the following derivation gives the sharper failure estimate
\begin{equation}\label{eq:random-failure-total}
\Pr[\text{pair failure}]\le\binom n2(3\,2^{-m}+p_{\rm small}+p_{\rm large}),
\end{equation}
where $m=n-2$ and $p_{\rm small},p_{\rm large}$ are defined below.

The binary Pauli label of a graph stabiliser is $(s,\Gamma s)$. Fixing $s_a=s_b=1$ and the $Z$ components at $a,b$ gives the linear equation $Ls_R=(x,y)^{\mathsf T}+\Gamma_{\{a,b\},\{a,b\}}(1,1)^{\mathsf T}$; full row rank ensures solvability. Before restriction to $W$, the local alternating form in Eq.~\eqref{eq:omega-local} has matrix
\begin{equation}\label{eq:alternating-block}
B_{S|T}=\begin{pmatrix}0&\Gamma_{S,T}\\\Gamma_{T,S}&0\end{pmatrix}.
\end{equation}
Its rank is $2\rank\Gamma_{S,T}$; deleting at most two rows and two columns in a basis adapted to $W$ proves Eq.~\eqref{eq:rank-omega}.

For the remaining conditions, choose arbitrary
local Pauli components $s_S,z_S$ on $S$. Extending
them to a trusted-only stabiliser requires the
unknown label $s_T$ to satisfy
\begin{equation}\label{eq:rank-linear-system}
\begin{pmatrix}
\Gamma_{\{a,b\},T}\\
\Gamma_{S,T}
\end{pmatrix}s_T
=
\begin{pmatrix}
-\Gamma_{\{a,b\},S}s_S\\
z_S-\Gamma_{S,S}s_S
\end{pmatrix}.
\end{equation}
The first block enforces trivial action at the
untrusted vertices, while the second fixes the
$Z$ components on $S$. If the coefficient
matrix has full row rank, every local Pauli
signature on $S$ is attainable. In particular,
two anticommuting restrictions can be chosen.
Interchanging $S$ and $T$ gives the third
condition in Eq.~\eqref{eq:cutrank-conditions}.
Hence, each of the three rank conditions
establishes condition (i) of
Lemma~\ref{lem:trusted-cut}.

For the random-graph estimate, let $m=n-2$.
The rows of the $2\times m$ matrix $L$ are
independent and uniform over $\mathbb F_2^m$.
Its rank-deficiency probability is
\begin{align*}
\Pr(\rank L<2)
&=1-(1-2^{-m})(1-2^{1-m})\\
&=3\cdot2^{-m}-2\cdot2^{-2m}.
\end{align*}

More generally, an $r\times t$ uniformly random
binary matrix fails to have full row rank only
if some nonzero binary combination of its rows
vanishes. Each such combination vanishes with
probability $2^{-t}$, so the union bound gives
\begin{equation*}
\Pr(\rank M<r)\leq(2^r-1)2^{-t}.
\end{equation*}
Applying this estimate to
$\Gamma_{\{a,b\}\cup S,R\setminus S}$ with $|S|=s\in\{1,2\}$
and summing over these subsets bounds the small-cut failure
probability by
\begin{equation}\label{eq:p-small}
p_{\rm small}\leq
\sum_{s=1}^{2}\binom ms
(2^{s+2}-1)2^{-(m-s)}.
\end{equation}

For $3\leq s\leq\lfloor m/2\rfloor$, failure
of the first rank condition requires all columns
of $\Gamma_{S,T}$ to lie in a common
two-dimensional subspace of $\mathbb F_2^s$.
The number of such subspaces is
\begin{equation*}
{s\brack2}_2
=\frac{(2^s-1)(2^s-2)}6
<\frac{2^{2s}}6.
\end{equation*}
For a fixed subspace, a uniform binary column
belongs to it with probability $2^{2-s}$.
Since the $m-s$ columns are independent, the
probability that all belong to it is
$2^{-(s-2)(m-s)}$. Summing over subspaces and over all cuts,
choosing the smaller side, gives
\begin{equation}\label{eq:p-large}
p_{\rm large}\leq
\frac16
\sum_{s=3}^{\lfloor m/2\rfloor}
\binom ms 2^{2s-(s-2)(m-s)}.
\end{equation}

The small-cut contribution is
$O(m^22^{-m})$. In the large-cut sum, the
$s=3,4,5$ terms are exponentially small up
to polynomial factors. For
$6\leq s\leq\lfloor m/2\rfloor$ and sufficiently
large $m$,
\begin{equation*}
2s-(s-2)(m-s)\leq-2m+12.
\end{equation*}
Using $\sum_s\binom ms\leq2^m$, the remaining
tail is $O(2^{-m})$. Taking the union bound
over all $\binom n2$ untrusted pairs gives
Eq.~\eqref{eq:random-failure-total}, whose
right-hand side vanishes as $n\to\infty$.
This supplies the specialised two-device estimate used in Proposition~\ref{thm:random}.

\section{Pauli strings and cut bounds for the five-cycle}
\label{app:robust}

The signed stabilisers in Table~\ref{tab:robust-paulis}
have expectation one on $\ket{C_5}$. Their trusted
restrictions are
\begin{equation*}
\begin{aligned}
P_{00}&=YIY,&P_{01}&=-ZZY,\\
P_{10}&=-YZZ,&P_{11}&=ZIZ.
\end{aligned}
\end{equation*}
For $Q=ZXZ$, the local anticommutation parities
are
\begin{equation}
\begin{array}{c|cccc}
S&00&01&10&11\\
\hline
\{2\}&1&0&1&0\\
\{3\}&0&1&1&0\\
\{4\}&1&1&0&0
\end{array}
\end{equation}
where $1$ denotes anticommutation and $0$
denotes commutation. Since $[Q,P_{xy}]=0$
globally, the complementary restrictions have
the same parities. The table therefore covers
all inequivalent bipartitions of the trusted
subsystem.

Exactly two contexts anticommute locally with
$Q$ across each trusted cut. Case (ii) of
Theorem~\ref{thm:robustgeneral} thus gives
$\mathcal W_{C_5}\leq2$ for every bipartition
splitting the trusted parties. The three
bipartitions leaving them intact have bound
$2\sqrt2$ by Eq.~\eqref{eq:stab-hybrid} and
the projected-score argument. These cases
cover all fifteen nontrivial bipartitions
of the five parties.

\subsection{Saturating strategy for the projected witness}
\label{app:c5-saturation}

For an explicit saturating strategy, let Alice
output $+1$ deterministically and restrict $R$ to
the joint $+1$ eigenspace of $Q=ZXZ$ and $J=XIX$.
On this two-dimensional subspace,
$P_{10}=P_{01}$ and $P_{11}=-P_{00}$, with
$\{P_{00},P_{01}\}=0$. Define the logical reflections
\begin{equation*}
L_0=\frac{P_{00}+P_{01}}{\sqrt2},\qquad
L_1=\frac{P_{01}-P_{00}}{\sqrt2}.
\end{equation*}
Bob shares a maximally entangled state with this
logical qubit and measures $L_y^{\mathsf T}$ in
its logical basis. Since $\Pi_+$ acts as the
identity, the score is
\begin{equation*}
\sqrt2\sum_y
\langle L_y^{\mathsf T}\otimes L_y\rangle=2\sqrt2.
\end{equation*}
This realisation is separable across $A|BR$.

\subsection{Gate and readout errors at a common shot budget}
\label{sec:gateerrors}

\begin{figure*}[!t]
\centering
\includegraphics[width=0.75\textwidth]{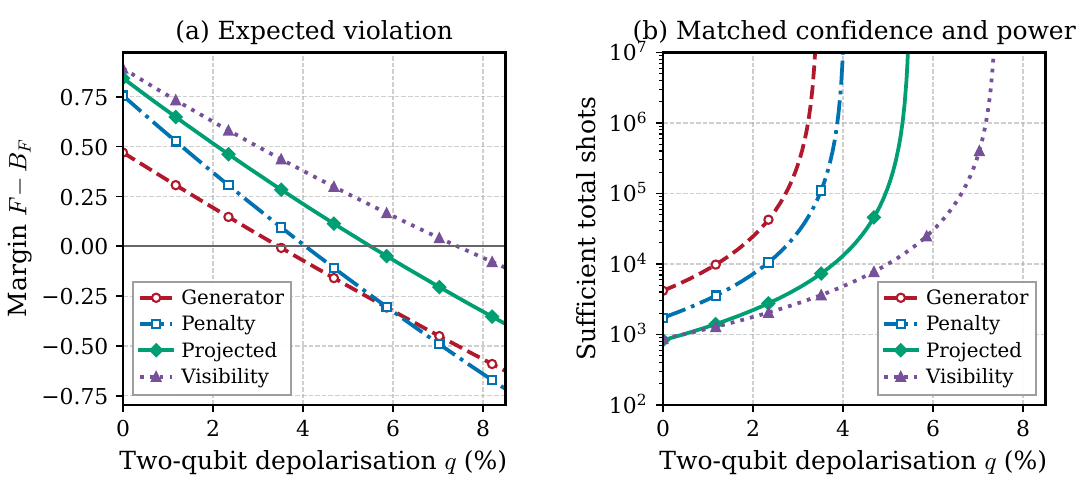}
\caption{\footnotesize Circuit-noise and finite-shot comparison at
$r_m=0.01$. (a) Expected scores relative to their
biseparable bounds, calculated using
Eq.~\eqref{eq:gateprop}. (b) Sufficient continuous
shot budgets from Eq.~\eqref{eq:shotbudget} for
$\alpha=\beta=0.01$. Only positive certification
margins are shown. The predictions assume independent
gate and readout errors.}
\label{fig:gatebudget}
\end{figure*}

The three-layer circuit in Fig.~\ref{fig:protocol}
could be implemented on a reconfigurable neutral-atom
processor, where parallel entangling gates and local
stabiliser readout have been
demonstrated~\cite{Bluvstein2022}.

We model each controlled-$Z$ gate on qubits $i,j$
as an ideal gate followed by two-qubit depolarisation,
\begin{equation*}
\mathcal D_q(\rho)
=(1-q)\rho+
q\frac{I_{ij}}4\otimes\Tr_{ij}\rho,
\end{equation*}
with independent binary readout flips of probability
$r_m$. Initialisation, basis rotations and the
intended untrusted measurements are taken ideal.

These parameters describe a noise model rather than
measured hardware fidelities. Trusted readout flips
are assumed calibrated and setting-independent;
they may equivalently be included as local
depolarisation before ideal Pauli measurements.
Implementation of the circuit alone does not
establish the required separation of the laboratories.

For each signed stabiliser string $S$, propagate
its Pauli label backwards through the five
controlled-$Z$ gates. Let $d_S$ count the gates
for which the propagated string has nonidentity
support on at least one gate qubit, and let
$w_S$ be its final-readout weight. The expected
correlator is
\begin{equation}\label{eq:gateprop}
\langle S\rangle_{q,r_m}
=(1-q)^{d_S}(1-2r_m)^{w_S}.
\end{equation}
The propagation counts for the chosen gate order are listed
in Appendix~\ref{app:gate-counts}.

At $r_m=0.01$, the gate-error thresholds for the
generator, penalty, projected and visibility
witnesses are approximately $0.0345$, $0.0405$,
$0.0550$ and $0.0743$, respectively.
Fig.~\ref{fig:gatebudget} compares the predicted
scores and corresponding shot budgets.

\begin{table*}[!t]
\caption{Sufficient Hoeffding shot budgets for
$\alpha=\beta=0.01$, obtained from
Eq.~\eqref{eq:shotbudget} with rounded setting counts.
The global-noise example has $v=0.90$ and no gate
or readout errors. The circuit example has
$q=r_m=0.01$ and no additional global noise.
The generator score uses the exact bound of
Proposition~\ref{prop:gen-exact}.}
\label{tab:shotbudget}
\begin{ruledtabular}
\begin{tabular}{lrrrr}
Model & Generator & Penalty & Projected & Visibility\\
\hline
Global noise $v=0.90$ & 13223 & 2302 & 992 & 951\\
Gate/readout $q=r_m=0.01$ & 8448 & 3153 & 1295 & 1212
\end{tabular}
\end{ruledtabular}
\end{table*}

At both working points in Table~\ref{tab:shotbudget}, the visibility
witness has the smallest sufficient shot budget. The circuit example
allocates 140 shots to each of six settings and 372 to the shared setting. The model does not
account for correlated errors, hardware throughput or setting-switch
overheads; it is an illustrative comparison of the specified scores.
Trusted calibration errors are addressed in Sec.~\ref{sec:visibility}.

\subsection{Randomised protocol and shot budget}\label{app:randomised-estimation}
\begin{figure*}[!t]
\centering\includegraphics[width=\textwidth]{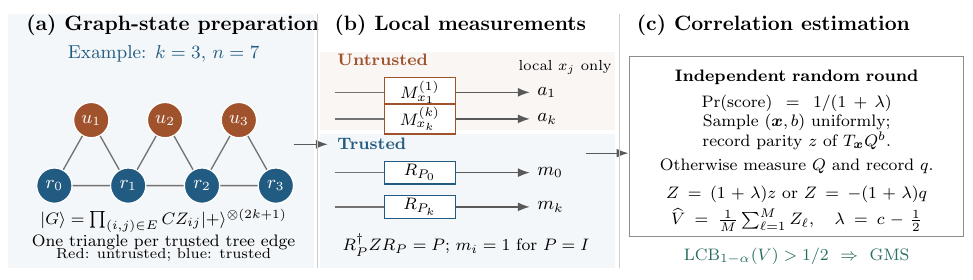}\\[4pt]
\includegraphics[width=.5\textwidth]{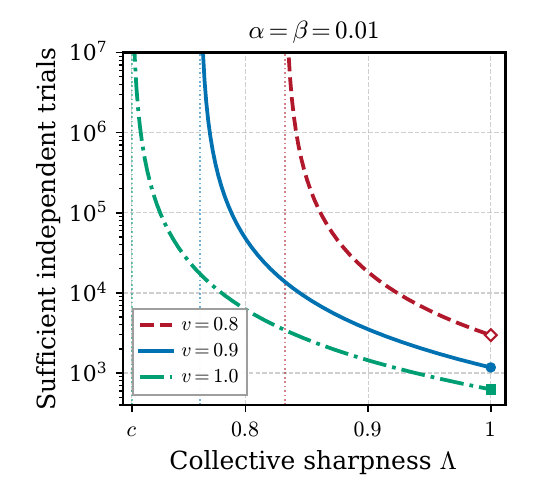}
\caption{\footnotesize Randomised certification for arbitrary $k$. Top: illustrative triangular-path preparation, local inputs and signed-parity estimator for three untrusted sites. Bottom: sufficient independent-trial budgets for the affine one-check witness at $\alpha=\beta=0.01$. Curves start only at positive predicted margin; their divergence is not a lower bound on optimal sample complexity.}\label{fig:general-protocol}\label{fig:random-shots}
\end{figure*}

Fig.~\ref{fig:general-protocol} complements the estimator in Sec.~\ref{sec:randomised-protocol}. The random setting choices are independent of the shared state; the untrusted laboratory receives only its own input. The lower confidence bound uses all rounds, including trusted-only rounds, without conditioning on the positive trusted sector.

\subsection{Circuit-noise propagation counts}
\label{app:gate-counts}

The counts in Eq.~\eqref{eq:gateprop} are obtained by propagating
each signed Pauli string backwards through the preparation circuit.
For the gate order $(01,23,12,34,40)$,
the binary Pauli labels are updated according to
$z_i\mapsto z_i\oplus x_j$ and
$z_j\mapsto z_j\oplus x_i$.
This gives
\begin{equation*}
d_S=(5,5,4,5,5,5,3,5)
\end{equation*}
for the strings in row-major order of
Table~\ref{tab:robust-paulis}, and
\begin{equation*}
d_{K_j}=(3,3,3,4,2)
\end{equation*}
for the generators in vertex order.

\section{Structural and finite-size certificate details}
\label{app:finite-details}

\subsection{Weight-two stabilisers}
\label{app:weight-two}

H\o yer, Mhalla, and Perdrix~\cite{HoyerMhallaPerdrix2006}
characterised the minimum vertex degree over the local-complementation
orbit of a graph as
\begin{equation*}
\delta_{\mathrm{loc}}(G)+1
=\min_{\emptyset\neq D\subseteq V}|D\cup\operatorname{Odd}_G(D)|,
\end{equation*}
where $\operatorname{Odd}_G(D)$ is the set of vertices with an odd
number of neighbours in $D$. The following direct argument establishes
the weight-two instance used in Proposition~\ref{prop:weighttwo}.

\textit{Proof of Proposition~\ref{prop:weighttwo}:}
A nonidentity graph stabiliser has the form
\begin{equation*}
S_{\mathbf s}\propto
X^{\mathbf s}Z^{\Gamma\mathbf s},
\end{equation*}
for a nonzero binary label $\mathbf s$. If its
support is precisely $\{u,v\}$, then
$\mathbf s$ must be $e_u$, $e_v$ or $e_u+e_v$.

For $\mathbf s=e_u$ or $e_v$, the corresponding
graph generator has weight two, implying that
the associated vertex has degree one.
For $\mathbf s=e_u+e_v$, vanishing support
outside $\{u,v\}$ requires
\begin{equation*}
\Gamma_{wu}=\Gamma_{wv}
\qquad
\forall\,w\notin\{u,v\}.
\end{equation*}
Thus, $u$ and $v$ have identical neighbours
outside the pair.

If $u$ and $v$ are adjacent, local complementation
at $u$ removes every other edge incident to $v$,
making $v$ a leaf. If they are nonadjacent,
connectedness guarantees a common neighbour $t$.
Local complementation at $t$ makes $u$ and $v$
adjacent while preserving their identical
neighbourhoods outside the pair. Complementation
at $u$ then makes $v$ a leaf.

Conversely, the generator of a leaf $\ell$
adjacent to $p$ is $X_\ell Z_p$, which has Pauli
weight two. Local Clifford transformations
preserve Pauli support, so the original graph
state also has a weight-two stabiliser.
\hfill$\square$

\subsection{Graph census and all-pair rank tests}
\label{app:graph-census}\label{sec:finite}

We enumerate all connected nonisomorphic simple
graphs with three to seven vertices in the graph
atlas~\cite{ReadWilson1998,Hagberg2008}. For each
unordered pair of untrusted vertices, we test the
nine choices of two-axis Pauli frames.

Graph stabilisers are represented by binary
vectors $(s,\Gamma s)$. For each frame, we select
stabilisers with the four required local Pauli
signatures and evaluate the conditions of
Lemma~\ref{lem:trusted-cut} across every
inequivalent trusted cut.

A basis of the trusted-only kernel suffices for
these tests. If two kernel elements anticommute
locally, some pair of basis elements must also
anticommute locally, by bilinearity of the
symplectic pairing. If the kernel restrictions
commute locally, replacing a witness stabiliser
by its product with a kernel element leaves
the local anticommutation parities unchanged.
Thus, the choice of stabiliser representative
does not affect the certificate in this case.

\begin{table}[tbp]
\caption{Exact graph-atlas census. The columns give
the number of connected graphs, graphs with at
least one certified pair, graphs with every pair
certified in some Pauli frame, and certified
pairs out of all pairs.}
\label{tab:atlas-new}
\begin{ruledtabular}
\begin{tabular}{rrrrr}
$n$ & Graphs & Some & Every & Pairs\\
\hline
3&2&2&2&6/6\\
4&6&6&2&20/36\\
5&21&21&5&134/210\\
6&112&112&51&1311/1680\\
7&853&853&511&16029/17913
\end{tabular}
\end{ruledtabular}
\end{table}

As shown in Table~\ref{tab:atlas-new}, all
994 connected graphs admit a certificate for
at least one pair and frame, although not every
pair is certified. These are counts of
nonisomorphic graphs, not local Clifford orbits.
Failure of the sufficient certificate does
not exclude saturation, unlike the explicit
fixed-frame obstruction in
Eqs.~\eqref{eq:counter-assembly}--\eqref{eq:counter-decomp}.

For each $6\leq n\leq20$, we sampled 100 independent
$G(n,1/2)$ graphs and evaluated Proposition~\ref{prop:rankcriterion}
for the pair $(0,1)$. Every pair was tested for all samples
through $n=14$ and for the first 20 samples at $n=15,16$.
None of these all-pair tests certified every pair. An independent
all-pair search at $n=17,18,19,20,21,22,23,24$ certified,
respectively, $0/20$, $0/20$, $1/20$, $2/20$, $2/10$,
$5/10$, $3/10$ and $5/10$ graphs. The fixed-pair success
fraction is $90/100$ at $n=20$. Fig.~\ref{fig:randomfinite}(d)
reports the empirical frequencies of the sufficient rank criterion.
For comparison, the full trusted-kernel test imposes $\rank L=2$
and requires the pairwise anticommutation masks of a basis of the
trusted kernel to span $E_R$ (Appendix~\ref{app:reduced-checks}).
On the same samples, the all-pair counts at $n=14,16,18,20,22,24$
are respectively $58/100$, $18/20$, $19/20$, $19/20$, $10/10$ and
$10/10$, compared with $0/100$, $0/20$, $0/20$, $2/20$, $5/10$
and $5/10$ for Proposition~\ref{prop:rankcriterion}. At $n=20$
the fixed-pair count is $100/100$. These are finite-sample
certificates under condition (i), not estimates of exact activation
probabilities. Fig.~\ref{fig:randomfinite}(d) shows only the
rank criterion of Proposition~\ref{prop:rankcriterion}.

The larger-size tests in Fig.~\ref{fig:randomfinite}(d)
use an equivalent implementation of
Proposition~\ref{prop:rankcriterion} that enumerates
graph cuts before selecting untrusted pairs.
For a cut $U|V\setminus U$ and a pair
$\{a,b\}\subset U$, define
\begin{equation*}
S=U\setminus\{a,b\},
\qquad
T=V\setminus U,
\end{equation*}
with $S,T\neq\varnothing$. If the original
cut matrix has rank at least five, removing
the two rows associated with $a,b$ leaves
rank at least three. The first condition in
Eq.~\eqref{eq:cutrank-conditions} then holds.
If the original cut matrix has full row rank
on $U$, the second condition holds.
Otherwise, the three rank conditions are
evaluated directly for the designated pair.

Enumerating the graph cuts and pairs in this
way includes every trusted cut up to complement.
We also test $\rank L=2$ for every pair.
Testing smaller cuts first permits early
rejection without changing the criterion.

The sampling parameters,
graph masks and implementations are given in Ref.~\cite{RoyGMSCode2026}.

\subsection{Reduced trusted-check sets}
\label{app:reduced-checks}

A full generating set of trusted-only
stabilisers is not always required. For two
trusted checks with binary labels $s,t$,
define their local anticommutation mask
\begin{equation*}
m(s,t)=
\left[
s\odot(\Gamma t)+t\odot(\Gamma s)
\right]_R,
\end{equation*}
where $\odot$ denotes componentwise multiplication
over $\mathbb F_2$. The parity
\begin{equation*}
\sum_{j\in S}m_j(s,t)
\end{equation*}
determines whether the two checks anticommute
on $S$.

Since the full stabilisers commute, every anticommutation mask
has even parity. The mask-rank characterisation of genuinely
entangled stabiliser subspaces is due to Makuta and
Augusiak~\cite{MakutaAugusiak2021}. Suppose
the masks generated by all pairs of selected
checks span the even-parity subspace
\begin{equation*}
E_R=
\left\{
m\in\mathbb F_2^R:
\sum_{j\in R}m_j=0
\right\}.
\end{equation*}
This is equivalent to the mask matrix having
rank $|R|-1$.

For any nontrivial trusted cut $S|T$, choose
$i\in S$ and $j\in T$. The vector $e_i+e_j$
belongs to $E_R$ and has odd parity on $S$.
Since the selected masks span $E_R$, at least
one selected mask must also have odd parity
on $S$. Thus, every trusted cut satisfies
condition (i) of Lemma~\ref{lem:trusted-cut}.
The mask-rank condition provides a certificate
without explicit enumeration of the trusted
cuts.

\begin{table}[t]
\caption{Reduced trusted-check sets for rank-certified
dense graphs, minimal under condition (i) alone.
The mask rank $n-3$ covers every trusted cut.
The penalty inequality requires $4+r$ correlators.}
\label{tab:sparse}
\begin{ruledtabular}
\begin{tabular}{rrrrr}
$n$ & Kernel rank & Selected $r$ & Mask rank & Terms\\
\hline
12&8&5&9&9\\
14&10&6&11&10\\
16&12&6&13&10\\
18&14&6&15&10\\
20&16&7&17&11
\end{tabular}
\end{ruledtabular}
\end{table}

Table~\ref{tab:sparse} gives examples obtained
by selecting independent kernel elements with
a fixed random seed for the first rank-certified
sample of each size. These sets are minimal among certificates using condition (i) alone: the mask
rank must equal $n-3$ and $r$ checks generate at most $r(r-1)/2$
pair masks~\cite{MakutaAugusiak2021}. Thus
$r\geq\lceil(1+\sqrt{1+8(n-3)})/2\rceil$, which is attained in
all five rows. Certificates using condition (ii) need not obey
this lower bound. The five-cycle instead uses
the single check $Q=K_3$, covering all trusted
cuts through condition (ii).

The selected 20-vertex graph has seven trusted checks with weights $(9,14,17,16,14,16,12)$. The minimum-weight representatives of the four $XY\times XY$ contexts each have weight seven. Under independent local depolarisation of strength
$p$ and sharp untrusted measurements, the penalty score is
\begin{equation*}
4(1-p)^7-(4-2\sqrt2)\sum_{j=1}^{7}[1-(1-p)^{w_j}].
\end{equation*}
The score exceeds $2\sqrt2$ for $p<0.008636\ldots$.

\section{Explicit non-GMS construction at the finite-visibility threshold}
\label{app:visibility}

We construct a biseparable realisation of the
full five-cycle assemblage at
\begin{equation*}
v_*=\frac{1}{3-2c},
\qquad c=\frac1{\sqrt2}.
\end{equation*}
Let $\ket{G_k}=Z^k\ket{C_5}$ denote the graph
basis, with binary labels represented by the
integers $k=\sum_{i=0}^4k_i2^i$.

Denote by $\sigma^{(a,b)}$ the ideal graph-state
assemblage with $X,Y$ measurement sharpnesses
$(a,b)$, and by $\sigma^{[i,j]}$ the sharp-measurement
assemblage of the state
\begin{equation*}
\rho^{[i,j]}
=\frac12\left(
\proj{G_i}+\proj{G_j}
\right).
\end{equation*}
Consider the mixture
\begin{equation}\label{eq:visibility-mixture}
\begin{split}
\sigma_*={}&\frac{v_*}{2}
\left(\sigma^{(c,1)}+\sigma^{(1,c)}\right)\\
&+\frac{1-v_*}{4}
\left(
\sigma^{[0,8]}+\sigma^{[3,11]}
+\sigma^{[0,9]}+\sigma^{[0,10]}
\right).
\end{split}
\end{equation}

The first two assemblages admit biseparable
realisations because one untrusted measurement
pair is jointly measurable. The remaining four
assemblages are generated by graph-diagonal
states. The differences between the binary
labels within each pair, expressed as bitwise
exclusive-or masks, are $8,8,9,10$. They
correspond to the action of $Z_3,Z_3,X_4,X_2$,
respectively, since
\begin{equation*}
X_i\ket{G_k}
\propto Z_{N(i)}\ket{G_k}.
\end{equation*}
Each pair mixture can therefore be written as
\begin{equation*}
\rho^{[i,j]}
=\frac12\left(
\proj{G_i}+P\proj{G_i}P
\right),
\end{equation*}
where $P$ is the corresponding single-qubit
Pauli operator on a trusted vertex. This is
complete dephasing in the eigenbasis of $P$,
an entanglement-breaking channel on that
vertex. Hence, each pair mixture is separable
across the cut isolating the affected trusted
vertex. All six contributions in
Eq.~\eqref{eq:visibility-mixture} are non-GMS,
and their weights sum to one. The four dephased strategies each
have $p_+=1/2$ and $\mathcal W_{C_5}=2$: one member of each pair
lies in the $Q=+1$ sector and has all four witness stabiliser
eigenvalues $+1$, while the other lies in the $Q=-1$ sector and
is annihilated by $\Pi_+$. The compatible-device strategies have
$p_+=1$ and $\mathcal W_{C_5}=2\sqrt2$. This establishes the
attainability of both points used in Fig.~\ref{fig:noise}(c).

To verify equality with the target assemblage,
expand the trusted conditional operators in
the Pauli basis. For the $X,Y$ measurement labels at the untrusted vertices,
the conditional operator coefficients are determined by
moments with factors $I,A_0,A_1$ and $I,B_0,B_1$ at the
untrusted sites and arbitrary Pauli factors on $R$. Here
$A_x,B_y$ denote the measured binary observables, including
any sharpness factors. For the sharp target realisation these
are ordinary Pauli moments with factors $I,X,Y$.

For example, if $P_R$ is a trusted Pauli string,
then
\begin{align*}
\Tr(P_R\sigma_{ab|xy})
=\frac14\big[
&\langle I\otimes I\otimes P_R\rangle\\
&+a\langle A_x\otimes I\otimes P_R\rangle\\
&+b\langle I\otimes B_y\otimes P_R\rangle\\
&+ab\langle A_x\otimes B_y\otimes P_R\rangle
\big].
\end{align*}
Equality of all accessible moments therefore
implies equality of every conditional operator.

For graph-diagonal states, the expectation of a Hermitian Pauli
string vanishes unless it belongs to the stabiliser group up to
an overall sign. The corresponding moments remain zero under
local outcome randomisation. It remains to match
the accessible stabiliser moments.

Write the signed stabilisers as
\begin{equation*}
K^s=\prod_{j=0}^4K_j^{s_j},
\qquad s\in\mathbb F_2^5.
\end{equation*}
Their local Pauli signatures are
$(s_j,(\Gamma s)_j)$. Excluding a $Z$-only
factor at either untrusted vertex leaves
the nonidentity masks
\begin{align*}
\mathcal S_{00}&=\{8\},\\
\mathcal S_{10}&=\{5,13,21,29\},\\
\mathcal S_{01}&=\{18,22,26,30\},\\
\mathcal S_{11}&=\{3,7,11,15,19,23,27,31\}.
\end{align*}
The subscripts $(x,y)$ here denote the binary
label components $(s_0,s_1)$ rather than the
measurement settings.

Since
\begin{equation*}
K^s\ket{G_k}
=(-1)^{s\cdot k}\ket{G_k},
\end{equation*}
the coefficient of $K^s$ in $\rho^{[i,j]}$ is
\begin{equation*}
\frac{(-1)^{s\cdot i}+(-1)^{s\cdot j}}2.
\end{equation*}
Summing this expression over the four
graph-basis pairs in Eq.~\eqref{eq:visibility-mixture}
gives
\begin{equation*}
\begin{split}
C(s)={}&
\frac{1+(-1)^{s_3}}2
\left[1+(-1)^{x+y}\right]\\
&+\frac{1+(-1)^{x+s_3}}2
+\frac{1+(-1)^{y+s_3}}2.
\end{split}
\end{equation*}
For $s\in\mathcal S_{00}$, we have $s_3=1$
and hence $C(s)=0$. For
$s\in\mathcal S_{10}\cup\mathcal S_{01}$,
the first term vanishes and the remaining
terms sum to one. For $s\in\mathcal S_{11}$,
the expression equals two. Thus,
\begin{equation*}
C(s)=x+y
\qquad\forall\,s\in\mathcal S_{xy}.
\end{equation*}

The mean coefficient of the two compatible-device
strategies is $(c^x+c^y)/2$. Consequently, the
coefficient of each accessible nonidentity
stabiliser in Eq.~\eqref{eq:visibility-mixture}
is
\begin{equation}
v_*\frac{c^x+c^y}{2}
+\frac{1-v_*}{4}(x+y)=v_*,
\end{equation}
where
\begin{equation*}
\frac{1-v_*}{4}
=\frac{v_*(1-c)}2.
\end{equation*}
The identity moment is one, and all accessible
nonstabiliser moments vanish. These are precisely
the moments of
\begin{equation*}
\rho_{v_*}
=v_*\proj{C_5}+(1-v_*)\frac{I_{32}}{32}.
\end{equation*}
The mixture in Eq.~\eqref{eq:visibility-mixture}
therefore reproduces the complete target
assemblage.

For $0\leq v<v_*$, write
\begin{equation*}
\sigma_v
=\frac{v}{v_*}\sigma_*
+\left(1-\frac{v}{v_*}\right)\sigma_0,
\end{equation*}
where $\sigma_0$ is the assemblage of the
maximally mixed state. Both terms are non-GMS.
Convexity establishes the converse for every
$v\leq v_*$ for sharp measurements, without relaxing the biseparable
quantum set. Eq.~\eqref{eq:single-noisy-interpolation} and the
joint-effect identity~\eqref{eq:noise-concentration} extend this explicit
model to the unequal-sharpness boundary of Proposition~\ref{thm:visibility}.

\section{Exact bound for the generator-sum witness}
\label{app:generator-exact}

We establish Proposition~\ref{prop:gen-exact}
by bounding the generator sum across every
bipartition of $C_5$.

Consider first a cut crossing an edge between
two trusted vertices. The corresponding graph
generators have anticommuting restrictions on
each side. For a product contribution, write
their expectations as $a_1b_1$ and $a_2b_2$,
where the factors refer to the two sides of
the cut. Local complementarity gives
\begin{equation*}
a_1^2+a_2^2\leq1,
\qquad
b_1^2+b_2^2\leq1.
\end{equation*}
These inequalities remain valid when the
untrusted factors are arbitrary Hermitian
contractions. Cauchy--Schwarz therefore yields
\begin{equation*}
a_1b_1+a_2b_2\leq1.
\end{equation*}
Each remaining generator contributes at most
one, giving a total bound of four.

If no trusted edge crosses the cut, the
trusted path $2,3,4$ lies entirely on one
side. Only the cuts $AB|R$, $A|BR$ and
$B|AR$ remain.

Across $AB|R$, the trusted restrictions of
$(K_0,K_4)$ and $(K_1,K_2)$ anticommute.
Each pair contributes at most $\sqrt2$,
while $K_3$ contributes at most one. Thus,
\begin{equation*}
\sum_{j=0}^4\langle K_j\rangle
\leq1+2\sqrt2<2+\sqrt5.
\end{equation*}

The cuts $A|BR$ and $B|AR$ are equivalent by
reflection symmetry. Across $A|BR$, Alice's
responses to the two binary settings can be
taken as deterministic signs $a_X,a_Z=\pm1$.
The corresponding operator on $BR$ is
\begin{align*}
H_{\mathrm{orig}}
={}&a_X\widehat Z_BZ_4
+a_Z\widehat X_BZ_2\\
&+\widehat Z_BX_2Z_3
+Z_2X_3Z_4+a_ZZ_3X_4.
\end{align*}
Dilating Bob's binary contractions to
reflections and applying Jordan's lemma
reduces the largest-eigenvalue bound to
two-dimensional blocks. In each block,
a suitable basis gives
\begin{equation*}
\widehat Z_B=Z_B,
\qquad
\widehat X_B=sX_B+c_0Z_B,
\end{equation*}
where $s^2+c_0^2=1$ and $s\geq0$.
Commuting blocks are included by taking
$s=0$.

Conjugate by the controlled-$Z$ gates of
the path on $B,2,3,4$,
\begin{equation*}
U=CZ_{B,2}CZ_{2,3}CZ_{3,4}.
\end{equation*}
Using
$CZ_{ij}X_iCZ_{ij}=X_iZ_j$
and the invariance of $Z_i$ under
controlled-$Z$ conjugation gives
\begin{align*}
UH_{\mathrm{orig}}U^\dagger
={}&a_XZ_BZ_4+a_ZsX_B\\
&+a_Zc_0Z_BZ_2
+X_2+X_3+a_ZX_4.
\end{align*}
The deterministic signs can be absorbed
by Pauli conjugations and a redefinition
of $c_0$ that preserves $s^2+c_0^2=1$.
The resulting operator is
\begin{equation}\label{eq:gen-H}
H=X_3+X_2+X_4+sX_B
+Z_BZ_4+c_0Z_BZ_2.
\end{equation}

The term $X_3$ acts on an independent qubit
and contributes at most one. The remaining
three-qubit operator,
\begin{equation*}
H'=X_2+X_4+sX_B+Z_BZ_4+c_0Z_BZ_2,
\end{equation*}
commutes with $X_BX_2X_4$. Its two parity
sectors have dimension four.

In the positive-parity sector, use the
ordered $X$-eigenbasis
\begin{equation*}
\{
\ket{+++},\ket{+--},\ket{-+-},\ket{--+}
\},
\end{equation*}
where the order of the qubits is $B,2,4$.
The corresponding matrix is
\begin{equation*}
H'_+=
\begin{pmatrix}
s+2&0&1&c_0\\
0&s-2&c_0&1\\
1&c_0&-s&0\\
c_0&1&0&-s
\end{pmatrix}.
\end{equation*}
Using the complementary basis in the
negative-parity sector changes the signs
of the diagonal entries while retaining
the off-diagonal entries.

Evaluating the characteristic polynomials
and using $s^2+c_0^2=1$ gives
\begin{equation}
f_\pm(z)=z\left(z^3-8z\mp8s\right).
\end{equation}
For $z>1+\sqrt5$,
\begin{equation*}
z^3-8z>8\geq8s,
\end{equation*}
since $z^3-8z=8$ at $z=1+\sqrt5$ and is
strictly increasing thereafter. Neither
parity block therefore has an eigenvalue
above $1+\sqrt5$. Including the independent
term $X_3$ yields
\begin{equation*}
H\preceq(2+\sqrt5)I.
\end{equation*}
The same bound holds before dilation and
across the reflected cut $B|AR$.

To establish tightness, choose $s=1$ and
$c_0=0$. Eq.~\eqref{eq:gen-H} becomes
\begin{equation*}
H=X_2+X_3+X_B+X_4+Z_BZ_4.
\end{equation*}
The first two terms contribute two on
$\ket+_2\ket+_3$. On the positive-parity
subspace $X_BX_4=+1$, the remaining
operator is
\begin{equation*}
X_B+X_4+Z_BZ_4
=
\begin{pmatrix}
2&1\\
1&-2
\end{pmatrix}
\end{equation*}
in the ordered basis
$\{\ket{++},\ket{--}\}$. Its eigenvalues
are $\pm\sqrt5$. Choosing the eigenstate
with eigenvalue $\sqrt5$, together with
deterministic responses at $A$ and undoing
the controlled-$Z$ conjugation on $BR$,
gives a realisation separable across
$A|BR$ with generator score $2+\sqrt5$.

Combining this saturating realisation with
the upper bounds across all bipartitions
proves Eq.~\eqref{eq:generator-bracket}.

\subsection{Colour-class benchmark with the original trust model}
\label{app:li-benchmark}

For comparison with the original model of
Ref.~\cite{Li2015}, the three colour classes of $C_5$
have sizes $2,2,1$. Their Eq.~(6) bounds the sum of
the three joint stabiliser-satisfaction probabilities
by $(3+\sqrt{11/2})/2$. The score equals three for
the ideal graph state and one for white noise, giving
$1+2v$ for the depolarised state. The corresponding
white-noise tolerance is
$(3-\sqrt{11/2})/4\simeq16.37\%$, using three global
measurement configurations. This benchmark retains
the original hybrid-model assumptions of
Ref.~\cite{Li2015} and is therefore not a comparison
under identical trust conditions.

\end{document}